\documentclass{article}

\usepackage{arxiv}

\usepackage[utf8]{inputenc}
\usepackage[T1]{fontenc}
\usepackage{amsmath}
\usepackage{amsfonts}
\usepackage{microtype}

\usepackage{url}
\usepackage{nicefrac}
\usepackage{lipsum}
\usepackage{xspace}
\usepackage{paralist}
\usepackage{balance}
\usepackage{refcount}

\usepackage{booktabs}
\usepackage{multirow}
\usepackage{siunitx}

\usepackage{graphicx}
\graphicspath{{./images/}}
\usepackage{subcaption}
\usepackage{tikz}
\usepackage{pgfplots}
\pgfplotsset{compat=1.18}

\usepackage[linesnumbered,algoruled,boxed,lined]{algorithm2e}
\SetKwRepeat{Do}{do}{while}

\usepackage{wasysym}
\usepackage{fontawesome5}

\usepackage[most]{tcolorbox}

\usepackage{natbib}
\usepackage{hyperref}
\usepackage{glossaries}
\usepackage{cleveref}

\newcommand{\fitnessDistWPs}{\ensuremath{\mathit{fit_{distWPs}}}\xspace}
\newcommand{\fitnessUnstable}{\ensuremath{\mathit{fit_{unstable}}}\xspace}
\newcommand{\vessel}{\ensuremath{\mathcal{V}}\xspace}
\newcommand{\simulate}{\ensuremath{\mathit{simulate}}\xspace}
\newcommand{\pathVessel}{\ensuremath{\mathit{p}}\xspace}
\newcommand{\subpathVessel}{\ensuremath{\mathit{sp}}\xspace}
\newcommand{\pathX}[1]{\ensuremath{x^{p}_{#1}}\xspace}
\newcommand{\pathY}[1]{\ensuremath{y^{p}_{#1}}\xspace}

\newcommand{\deltaSearchSpace}{\ensuremath{\Delta}\xspace}
\newcommand{\numWaypoints}{\ensuremath{\mathit{N_w}}\xspace}
\newcommand{\waypointDim}{\ensuremath{\mathit{N_d}}\xspace}
\newcommand{\lengthSubpath}[1]{\ensuremath{L_{#1}}\xspace}

\newcommand{\waypointGeneric}{\ensuremath{\mathit{wp}}\xspace}
\newcommand{\waypointStart}{\ensuremath{\mathit{wp_{start}}}\xspace}
\newcommand{\waypointEnd}{\ensuremath{\mathit{wp_{end}}}\xspace}
\newcommand{\setWaypointsGeneric}{\ensuremath{\mathcal{WP}}\xspace}
\newcommand{\waypointGenericIndex}[1]{\ensuremath{\waypointGeneric_{#1}}\xspace}

\newcommand{\waypointOrig}{\ensuremath{\waypointGeneric^o}\xspace}
\newcommand{\setWaypointsOrig}{\ensuremath{\setWaypointsGeneric_o}\xspace}

\newcommand{\waypointOrigIndex}[1]{\ensuremath{\waypointOrig_{#1}}\xspace}
\newcommand{\waypointOrigX}[1]{\ensuremath{v^{o}_{x, #1}}\xspace}
\newcommand{\waypointOrigY}[1]{\ensuremath{v^{o}_{y, #1}}\xspace}

\newcommand{\setWaypointsModIndex}[1]{\ensuremath{\setWaypointsGeneric_{#1}}\xspace}

\newcommand{\waypointMod}{\ensuremath{\waypointGeneric}\xspace}
\newcommand{\setWaypointsMod}{\ensuremath{\setWaypointsGeneric}\xspace}
\newcommand{\waypointModIndex}[1]{\ensuremath{\waypointMod_{#1}}\xspace}

\newcommand{\minWPdist}{\ensuremath{\mathit{minWPdist}}\xspace}
\newcommand{\Atwelve}{\ensuremath{\hat{A}}\textsubscript{12}\xspace}

\newcommand{\searchVariables}{\ensuremath{\overline{k}}\xspace}
\newcommand{\searchVariable}{\ensuremath{k}\xspace}
\newcommand{\searchValue}{\ensuremath{v}\xspace}
\newcommand{\searchValues}{\ensuremath{\overline{v}}\xspace}

\newcommand{\resmus}{\texttt{Remus100}\xspace}
\newcommand{\nspauv}{\texttt{Nspauv}\xspace}
\newcommand{\mariner}{\texttt{Mariner}\xspace}

\newcommand{\neglibleStrength}{\texttt{negligible}\xspace}
\newcommand{\smallStrength}{\texttt{small}\xspace}
\newcommand{\mediumStrength}{\texttt{medium}\xspace}
\newcommand{\largeStrength}{\texttt{large}\xspace}
\newcommand{\noDifference}{\texttt{ND}\xspace}
\newcommand{\signLevel}{\ensuremath{\alpha}\xspace}

\newcommand{\maxEval}{\texttt{MaxEval}\xspace}

\newcommand{\LengthWindow}{\ensuremath{L_{window}}\xspace}
\newcommand{\samplingFreq}{\ensuremath{\Delta_{sample}}\xspace}

\newcommand{\leftarrowapproach}{\(\leftarrow\)\xspace} 
\newcommand{\rightarrowapproach}{\(\rightarrow\)\xspace} 

\newcommand{\circlesize}{0.1cm} 

\newcommand{\Negligible}{%
\tikz[baseline=-0.6ex]{
\draw[line width=0.2pt] (0,0) circle (\circlesize);
}\xspace
}
\newcommand{\SmallEffect}{%
\tikz[baseline=-0.6ex]{
\draw[line width=0.2pt] (0,0) circle (\circlesize);
\fill (0,0) circle (0.02cm);
}\xspace
}

\newcommand{\MediumEffect}{%
\tikz[baseline=-0.6ex]{
\draw[line width=0.2pt] (0,0) circle (\circlesize);
\path[clip] (0,0) circle (\circlesize);
\fill (-\circlesize, -\circlesize) rectangle (0, \circlesize);
}\xspace
}

\newcommand{\LargeEffect}{%
\tikz[baseline=-0.6ex]{
\fill (0,0) circle (\circlesize);
}%
}

\newcommand{\stablepath}{\ensuremath{\subpathVessel_{st}}\xspace}
\newcommand{\unstablepath}{\ensuremath{\subpathVessel_{un}}\xspace}
\newcommand{\missingPath}{\ensuremath{\subpathVessel_{miss}}\xspace}

\newcommand{\approach}{\texttt{IncWP}\xspace}
\newcommand{\IncrementSearch}{\texttt{IncWP}\xspace}
\newcommand{\KneeSel}{\ensuremath{\IncrementSearch_{KP}}\xspace}
\newcommand{\RandomSel}{\ensuremath{\IncrementSearch_{Rnd}}\xspace}
\newcommand{\KmeansSel}{\ensuremath{\IncrementSearch_{Kmeans}}\xspace}
\newcommand{\MaxInstabilitySel}{\ensuremath{\IncrementSearch_{Unst}}\xspace}
\newcommand{\MinDiffWP}{\ensuremath{\IncrementSearch_{Prox}}\xspace}
\newcommand{\fullWptSearch}{\texttt{FullWP}\xspace}
\newcommand{\RandomSearch}{\texttt{RandomSearch}\xspace}

\usepackage[most]{tcolorbox}
\newcommand{\conclusion}[1]{\begin{tcolorbox}[size=title, colframe=white, width=1\linewidth, colback=gray!20, breakable=true]
#1
\end{tcolorbox}}

\title{Incremental Search-based Test Generation for Navigation Software in Maritime Autonomous Vessels}

\author{
  Karoline Nylænder \\
  Simula Research Laboratory and \\
  Oslo Metropolitan University \\
  Kristian Augusts gate 23 \\
  0164 Oslo, Norway \\
  \texttt{karolinen@simula.no} \\
  \And
  Aitor Arrieta \\
  Mondragon University \\
  Mondragon, Spain \\
  \texttt{aarrieta@mondragon.edu} \\
  \And
  Shaukat Ali \\
  Simula Research Laboratory \\
  Kristian Augusts gate 23 \\
  0164 Oslo, Norway \\
  \texttt{shaukat@simula.no} \\
  \And
  Paolo Arcaini \\
  Simula Research Laboratory \\
  Kristian Augusts gate 23 \\
  0164 Oslo, Norway \\
  \texttt{paolo@simula.no} \\
  \And
  Fuyuki Ishikawa \\
  National Institute of Informatics \\
  2-1-2 Hitotsubashi, Chiyoda-ku \\
  Tokyo 101-8430, Japan \\
  \texttt{f-ishikawa@nii.ac.jp} \\
}

\begin{document}

\maketitle
\begin{abstract}
Ensuring the reliability of navigation software in autonomous vessels (AVs) through simulation-based testing is challenging due to high simulation costs. The navigation software is often waypoint-based, where an AV follows a given set of waypoints to reach its destination safely. Generating all waypoints simultaneously (i.e., a global search approach) to test the navigation software results in a high-dimensional search space and high simulation cost, as each generated test must be evaluated by executing the full trajectory. Such an approach may miss failures that occur early in navigation.
To this end, we propose \approach, a multi-objective evolutionary strategy that decomposes a path defined by a set of waypoints into incremental evaluations of waypoints by fixing previously tested waypoints and evolving only the current waypoint. We conducted an empirical evaluation in the Marine System Simulator to test the navigation software of three AVs: one overwater vessel and two underwater vessels. The results demonstrated that \approach is more efficient than global search methods in terms of computational time. Moreover, \approach identifies navigation failures much faster, in the order of minutes rather than hours. Our results show that waypoint decomposition can improve testing efficiency and enable early detection of failures in the navigation software.
\end{abstract}


\section{Introduction}

The maritime industry is undergoing a rapid digital transformation towards greater autonomy, driven by projects such as the Yara Birkeland, the world’s first fully electric autonomous container ship~\cite{negenborn2023autonomous}. Regulatory bodies, most notably the International Maritime Organization (IMO), have defined four distinct degrees of autonomy to ensure that safety frameworks keep pace with these technological developments~\cite{imo_autonomous_shipping}. As vessels transition to fully autonomous operations, compliance with navigation rules such as the IMO (COLREGs) becomes critical~\cite{COLREG1972}. However, testing these systems remains challenging due to unpredictable environmental conditions, such as wind and sea currents, which can cause a vessel to drift off course and violate safety protocols.

Despite the critical importance of testing, ensuring the reliability of autonomous vessels (AVs) is hindered by their complexity, including software complexity and the resources required for real-world testing. An alternative is simulation-based testing, the focus of this paper. In this setting, an AV is tested with various waypoints to assess whether it reaches its destination safely and efficiently. Search-based approaches (e.g., \cite{searchVesselsGECCO2025}) often generate the entire set of waypoints to test AVs, thereby requiring exploration of a large search space and consequently increasing simulation time. Thus, in addition to significantly increasing computational cost, it can delay the detection of navigation failures, which may occur at early waypoints and therefore would not require simulation of the entire path.

Methods such as steady-state evolutionary algorithms and greedy sequential search have been used in other domains to handle high-dimensional space~\cite{surveyConstraints}, AV testing has not yet effectively explored such an incremental approach to explore waypoints, which can reduce computational cost. Several algorithms have also been proposed for efficient route planning, such as multi-objective optimization for cross-ocean navigation by \citet{zhao2024ship}. Traditional path-finding methods like Dijkstra and $A^*$ work well in static environments but struggle in dynamic marine settings~\cite{zhao2024ship}. More advanced methods, including Multi-Objective Path-Based $D^*$~\cite{ren2022multi} and Bézier curve-based planning~\cite{liu2024mobile}, show that navigation can be decomposed for optimization. However, AV testing approaches still need to better exploit this incremental approach to achieve more efficient discovery of navigation failures.

Thus, to efficiently identify failures in AV navigation software, we propose a multi-objective search-based testing approach (\approach), an incremental search that decomposes the entire path defined by a set of waypoints into a smaller subset of waypoints. To select such a subset of waypoints, we implemented five selection strategies: \KneeSel, \MaxInstabilitySel, \MinDiffWP, \RandomSel, and \KmeansSel, each designed to manage search complexity by selecting different starting waypoint(s) from the Pareto front.

We empirically evaluate \approach using the Marine System Simulator by testing the navigation software of three AVs, i.e., \mariner, \resmus, and \nspauv. Our results show that the incremental waypoint strategy significantly improves testing efficiency, identifying navigation failures in minutes rather than hours compared to a full waypoint search approach. Furthermore, \approach can detect failures earlier in the navigation, thereby reducing both computational cost and overall testing time. More importantly, our results also indicate that \approach can uncover failures not detected by a full waypoint search strategy, such as in the \mariner case study. Our results also showed that objective-guided selection variations, particularly \MaxInstabilitySel and \KneeSel, are crucial for rapid failure discovery.

The remainder of this paper is structured as follows. \Cref{sec:preliminaries} provides the preliminaries and formal definitions for waypoint navigation. The overview and description of \approach are described in \Cref{sec:approach}. \Cref{sec:experimentDesign} provides the empirical evaluation design, covering the research questions, case studies, and evaluation metrics. \Cref{sec:results} provides the results for each research question. The discussion of the findings, the practical implications, and threats to validity are provided in \Cref{sec:discussion}. \Cref{sec:related} provides a summary of related works. Finally, \Cref{sec:conclusion} concludes the paper and suggests directions for future work.
\section{Preliminaries}\label{sec:preliminaries}
We represent an AV and its associated \textit{navigation software} as \vessel. In particular, we consider \textit{waypoint}-based navigation software that guides the AV through a set of predefined \textit{waypoints}. A waypoint \waypointGeneric is a coordinate destination point. \waypointDim identifies the number of dimensions of the waypoint; \waypointDim is 2 or 3, depending on whether it is an overwater or underwater vessel, respectively. For an overwater AV, a waypoint is defined in a North-East coordinate system with two dimensions (i.e., $\waypointGenericIndex{i} = (x_i,$ $y_i)$). For an underwater AV, the waypoint is defined in a North-East-Down coordinate system with 3 dimensions (i.e., $\waypointGenericIndex{i} = (x_i,$ $y_i,$ $z_i)$). 

A path \pathVessel is defined as a set of \numWaypoints waypoints $\setWaypointsGeneric = \{\waypointGenericIndex{1},$ $\ldots,$ $\waypointGenericIndex{\numWaypoints}\}$ that \vessel must navigate through. $\setWaypointsOrig = \{\waypointOrigIndex{1},$ $\ldots,$ $\waypointOrigIndex{\numWaypoints}\}$ is the original set of waypoints that \vessel is originally supposed to follow. Waypoints placement must ensure that \vessel has sufficient space to navigate smoothly between them. Specifically, each pair of consecutive waypoints \waypointGenericIndex{i} and \waypointGenericIndex{i+1} cannot be closer than \minWPdist. The value of \minWPdist is configurable and depends on the specific AV.

Environmental disturbances, such as wind or sea currents, or obstacles that block the planned trajectory, can cause \vessel to deviate from its planned trajectory. 
Given a set of waypoints going from \waypointGenericIndex{1} to \waypointGenericIndex{\numWaypoints}, the obtained path \pathVessel that \vessel follows can be formulated as \Cref{eq:pathFromSimulation}, with (\pathX{j}, \pathY{j}) representing the \vessel position at sampling point $j$ and \lengthSubpath{} being the total number of sampling points. We use the notation \simulate to indicate that the path is obtained by simulating \vessel over \setWaypointsGeneric.
\begin{equation} \label{eq:pathFromSimulation}
\pathVessel = \{(\pathX{1}, \pathY{1}), \ldots, (\pathX{\lengthSubpath{}}, \pathY{\lengthSubpath{}})\} = \simulate(\vessel, \setWaypointsGeneric) 
\end{equation}
A path \pathVessel goes through all the waypoints in \setWaypointsGeneric; we can split \pathVessel into $\numWaypoints-1$ sub-paths, each connecting two consecutive waypoints. A sub-path $\subpathVessel_i$ is described as in \Cref{eq:pathFromSubpathsSub}, where $\subpathVessel_i$ is the path segment extracted from the global simulation, from \waypointGenericIndex{i-1} to \waypointGenericIndex{i}, with \lengthSubpath{i-1} and \lengthSubpath{i} being the number of sampling points when \vessel arrives at the respective waypoints.
\begin{equation} \label{eq:pathFromSubpathsSub}
\subpathVessel_i = \{(\pathX{\lengthSubpath{i-1}}, \pathY{\lengthSubpath{i-1}}), \ldots, (\pathX{\lengthSubpath{i}}, \pathY{\lengthSubpath{i}})\} = \simulate(\vessel, \{\waypointGenericIndex{i-1}, \waypointGenericIndex{i}\}) 
\end{equation}

Given that a sub-path $sp_i$ is defined by from $wp_{i-1}$ to $wp_i$ , the earliest valid segment begins at $i = 2$. The global path can therefore be formally expressed as a sequence of these constituent sub-paths: 
\begin{equation} \label{eq:pathFromSubpaths}
\pathVessel = \{\subpathVessel_2, \subpathVessel_3, \ldots, \subpathVessel_{\numWaypoints}\} = \simulate(\vessel, \setWaypointsGeneric) 
\end{equation}

\begin{figure}
\centering
\includegraphics[width=0.9\linewidth]{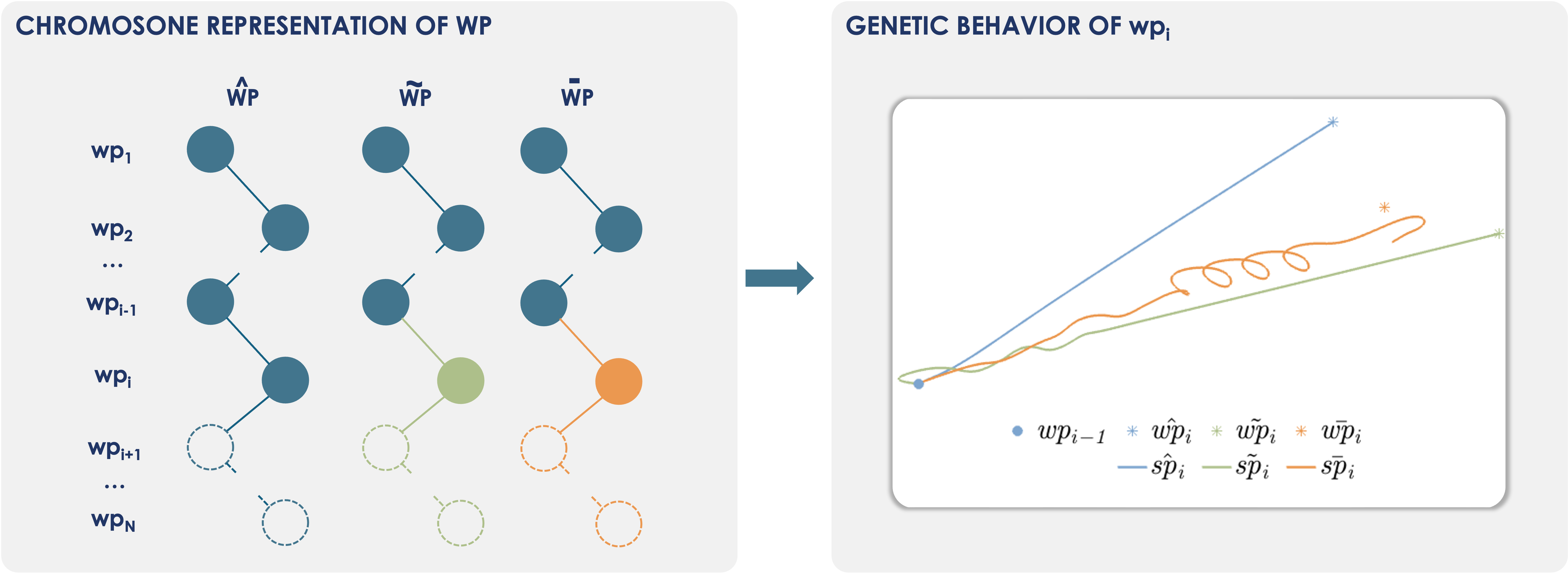}
\caption{Illustration of how different sets of waypoints can be represented as chromosomes, which gives different genetic behaviors (types of paths). The simulated path between \waypointGenericIndex{i-1} and \waypointGenericIndex{i} is presented as $\subpathVessel_{i}$. The different types of paths are also illustrated as $\hat{\subpathVessel}$, $\Tilde{\subpathVessel}$, and $\bar{\subpathVessel}$ for the path types \stablepath, \unstablepath, and \missingPath, respectively.}
\label{fig:chromosonePathIllustration} 
\end{figure}

The vessel sub-path behavior is affected by its starting waypoint, \waypointStart, (i.e, \waypointGenericIndex{i-1}) and its goal waypoint, \waypointEnd (i.e., \waypointGenericIndex{i}). Therefore, we can describe its behavior based on the corresponding \subpathVessel and categorize it into three types. Firstly, if \vessel is unsuccessful in reaching \waypointEnd, the sub-path is considered missing (\missingPath). If \vessel reaches \waypointEnd, the sub-path is either unstable (\unstablepath) or stable (\stablepath) based on the stability of the navigation. 

\section{\approach: Proposed Incremental Test Generation Approach}\label{sec:approach}
In this section, we describe our approach, starting with an overview and motivation in \Cref{subsec:overview}. Next, we present our solution encoding in \Cref{subsec:solutionencoding}, the objective functions in \Cref{subsec:objectiveFunc}, and the waypoint selection strategy in \Cref{subsec:selectionMethods}.

\subsection{Overview of the Approach} \label{subsec:overview}
One of the primary challenges in testing waypoint-guided AV lies in the high computational cost of simulations. Traditional search-based techniques typically evolve the entire \setWaypointsGeneric simultaneously~\cite{jmse11030615, altan2023safeway}. However, this whole \setWaypointsGeneric evolution presents two major drawbacks.

First, the simulator must execute the entire \setWaypointsGeneric to evaluate a single candidate \setWaypointsGeneric, resulting in significant detection latency, i.e., the time delay required to detect if a \waypointGeneric might cause undesired behavior. Secondly, the search space for the entire \setWaypointsGeneric is high-dimensional, often causing the search to overlook critical failures that might occur at the first waypoints in the set. In maritime operations, navigation is inherently sequential; a vessel must successfully reach one waypoint before the navigation software plans for the next one. This creates a dependency: an early navigation failure, such as the vessel getting stuck in a loop of drifting off-course between the first waypoints, effectively ends path planning and renders the rest of the simulation useless.

Furthermore, navigation stability might be highly sensitive to the spatial relationship between consecutive waypoints. The relative distance and angle between two waypoints, \waypointGenericIndex{i} and \waypointGenericIndex{i+1}, define specific navigation constraints that the vessel must satisfy to maintain a stable trajectory. When evolving a full \setWaypointsGeneric simultaneously, these localized geometric tensions can be neglected within the broader search space, making it difficult to find a global \setWaypointsGeneric that triggers navigation failures. 

To address these challenges, we propose \approach. Instead of evolving the entire set of waypoints at once, \approach decomposes the search into incremental \waypointGeneric searches. By fixing the previous waypoints and only evolving the current waypoint, the search mimics how navigation software follows the \setWaypointsGeneric. This ensures that:
\begin{inparaenum}
\item Failures in the earlier waypoints are explored first, preventing the search from wasting computational power and time on waypoints the vessels might never reach.
\item Detection latency is reduced, as there is no need to wait for the simulation of the entire \setWaypointsGeneric to evaluate the success of the current \waypointGeneric.
\end{inparaenum}

In summary, \approach is cast as a multi-objective optimization problem. Each waypoint can be conceptualized as a sequence of evolutionary searches, where the modified waypoints are the variables and the resulting vessel behavior is the observed outcome. 

To propagate the search for the next incremental search, we apply a selection strategy based on the current Pareto front. By selecting a specific behavior from the Pareto front (such as the most unstable or the closest to \waypointOrig), we ensure that the complexity of the search grows incrementally while maintaining relevance to the vessel's previous state. The selection process guides the incremental search toward specific types of navigation vulnerabilities of interest.

\begin{figure}[!tb]
\centering
\includegraphics[width=\linewidth]{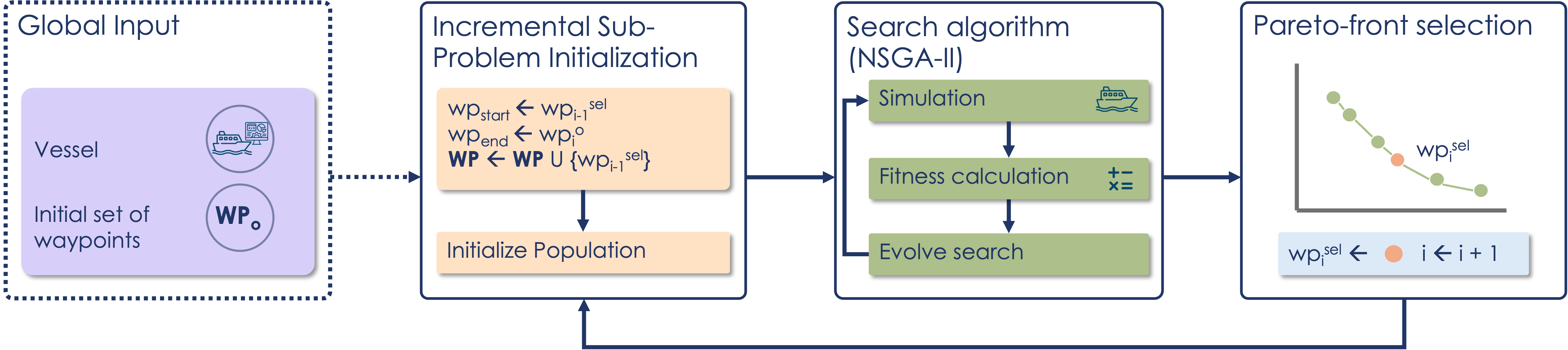}
\caption{
Overview of \approach. Global parameters serve as the initial input (dotted border), after which the waypoint sub-searches are evaluated incrementally over multiple iterations (solid borders).
}
\label{fig:approachOverview}
\label{fig:wpSelection}
\end{figure}

The overview of the approach is presented in Algorithm~\ref{alg:algorithmFlow} with the flow illustrated in \Cref{fig:approachOverview}.
\begin{algorithm}[!tb]
\caption{\approach - Incremental Waypoint Evolution Process}\label{alg:algorithmFlow}
\small
\KwIn{$\setWaypointsOrig = \{\waypointOrigIndex{1}, \ldots, \waypointOrigIndex{\numWaypoints}\}$ (original waypoints)}
\KwIn{\vessel (AV navigation software)}
\KwOut{$\setWaypointsGeneric = \{\waypointOrigIndex{1}, \ldots, \waypointModIndex{\numWaypoints}\}$ (modified waypoints)}
\BlankLine
\waypointStart $\gets$ \waypointOrigIndex{1}\; 
\setWaypointsGeneric $\gets$ \waypointStart \tcp*[r]{Initialize approach}

\For{$i \gets 2$ \KwTo $\numWaypoints$}{
\waypointEnd $\gets$ \{\waypointOrigIndex{i}\}\; 
$g \gets 0$ \tcp*[r]{Generation counter}
$(\mathcal{P}, \mathcal{F}) \gets (\emptyset, \emptyset)$ \label{algline:initArchives}\tcp*[r]{Initialize archives}

$\mathbf{P}^{(0)} \gets \text{Initialize\_population}(\waypointEnd)$ \label{algline:updateParams}\;

\vspace{1mm}

\While{budget is not exceeded}{ 
$\mathbf{SP}^{(g)} \gets \text{Simulate\_population}(\waypointStart, \mathbf{P}^{(g)})$ \label{algline:navigation} \tcp*[r]{\Cref{sec:preliminaries}}

$\mathbf{F}^{(g)} \gets \text{Fitness\_calculation}(\setWaypointsGeneric, \mathbf{P}^{(g)}, \mathbf{SP}^{(g)})$ \label{algline:fitness} \tcp*[r]{\Cref{subsec:objectiveFunc}}

$(\mathcal{P}, \mathcal{F}) \gets (\mathcal{P} \cup \{\mathbf{P}^{(g)}\}, \mathcal{F} \cup \{\mathbf{F}^{(g)}\})$ \label{algline:archive} \tcp*[r]{Archive generation $g$ state}

$\mathbf{P}^{(g+1)} \gets \text{Evolve\_population}(\mathbf{P}^{(g)}, \mathbf{F}^{(g)})$ \label{algline:evolve}\;
$g \gets g + 1$\;\label{algline:updateGenCounter}
}
\vspace{1mm}
$\waypointStart \gets \text{Select\_waypoint}(\mathcal{P}, \mathcal{F})$ \label{algline:selection} \tcp*[r]{\Cref{subsec:selectionMethods}}
\setWaypointsGeneric $\gets$ \setWaypointsGeneric $\cup$ \{\waypointStart\} \label{algline:updateWPset} \tcp*[r]{Update for next waypoint}
}
\Return \setWaypointsGeneric\;
\end{algorithm}
\approach takes in input the original set of waypoints, \setWaypointsOrig, and the AV navigation software, \vessel, with its corresponding environment. Then, it searches for each \waypointGeneric in \setWaypointsGeneric. The approach is iterative: it sequentially searches the waypoints in \setWaypointsGeneric, keeping the previous waypoints fixed and the future waypoints unknown. This mimics the operational logic of waypoint navigation software, which follows one waypoint after another. \Cref{subsec:solutionencoding,subsec:objectiveFunc,subsec:selectionMethods} describe the different parts of \approach.

\subsection{Solution Encoding}\label{subsec:solutionencoding}
In \approach, the {\it search variables} \searchVariable represent a set of $\numWaypoints - 1$ waypoints that define the modified set of waypoints that \vessel must follow during navigation. While \searchVariable represents the global set of variables for the entire trajectory, the search is performed incrementally, going from \waypointGenericIndex{2} to the last \waypointGenericIndex{\numWaypoints}. We do not search for the first waypoint, that is the same as that of \setWaypointsOrig (i.e., \waypointOrigIndex{1}), as it is the vessel's current starting point, and it must be common to all the \vessel's paths.

For each incremental search step \textit{i}, the active search variables are the current waypoint \waypointGenericIndex{i}, while the preceding waypoints \{\waypointGenericIndex{1}, \ldots, \waypointGenericIndex{i-1}\} are kept fixed. For simplicity, in the following, we consider an overwater AV (the formalization for an underwater AV is similar); so, the search variables for the i-th waypoint are its coordinates, $\searchVariable_i = (\searchVariable_{i, x},$ $\searchVariable_{i, y})$, while the previous (i-1) waypoints are kept fixed.

A \textit{solution} (or \textit{individual}) in a given incremental step is a concrete assignment $\searchValues_i = \{\searchValue_{x,i},$ $\searchValue_{y,i},$\}, that defined the modified waypoint \waypointGenericIndex{i}. 

Since the generated set of waypoints \setWaypointsMod must be similar to the original set of waypoints $\setWaypointsOrig = \{\waypointOrigIndex{1},$ $\ldots,$ $\waypointOrigIndex{\numWaypoints}\}$, the search space of variables \searchVariables is defined in the neighborhood of the values of $\setWaypointsOrig =$ $\{(\waypointOrigX{1}, \waypointOrigY{1}),$ $\ldots,$ $(\waypointOrigX{\numWaypoints}, \waypointOrigY{\numWaypoints})\}$. Specifically, for each pair of variables $\searchVariable_{i,x}$, $\searchVariable_{i,y}$ (with $i \in \{2, \ldots, \numWaypoints\}$), their search spaces are $[\waypointOrigX{i} - \deltaSearchSpace, \waypointOrigX{i} + \deltaSearchSpace]$ and $[\waypointOrigY{i} - \deltaSearchSpace, \waypointOrigY{i} + \deltaSearchSpace]$, where \deltaSearchSpace is a hyperparameter of the approach. 

As explained in \Cref{sec:preliminaries}, consecutive waypoints must be at least at a distance of \minWPdist. Solutions generated by \approach could violate such a constraint. Therefore, for each individual, \approach checks if the constraint is satisfied and, if it is not, it discards the individual (i.e., following a death penalty approach~\cite{surveyConstraints}).

\subsection{Objective functions}\label{subsec:objectiveFunc}
\approach has two competing objectives that capture the overall goal of the approach, i.e., finding the minimal variation of the original waypoints \setWaypointsOrig that are challenging for \vessel. Although the search is conducted for an individual \waypointGenericIndex{i}, the previous waypoints are fixed and are included in the fitness calculation. This provides comparable fitness across variations of the approach and guides the search to consider the entire \setWaypointsGeneric. Therefore, the fitness is calculated for \setWaypointsModIndex{i}, which consists in the fixed selected $i-1$ previous waypoints and the current individual \waypointGenericIndex{i}.

The first objective aims to minimize the distance between the original set of waypoints, \setWaypointsOrig, and the current set of waypoints,\setWaypointsModIndex{i}.
The idea behind this fitness is that the smaller the change of the \setWaypointsGeneric, the more likely the change is to occur in practice.
This objective can be formalized as the Euclidean distances between \setWaypointsModIndex{i} and the first $i$-th waypoints of \setWaypointsOrig, i.e.,
\begin{equation}\label{eq:fitnessDistWPs}
\fitnessDistWPs(\setWaypointsModIndex{i}) = \sqrt{\sum_{j = 2}^{i}((\waypointOrigX{j} - \searchValue_{x,j})^2 + (\waypointOrigY{j} - \searchValue_{y,j})^2)}
\end{equation}

The second objective aims at finding {\it unstable paths}. Intuitively, a path is more unstable when it deviates significantly from the optimal path, which is the straight line between two consecutive waypoints.

The length of the sub-path, $|\subpathVessel_{i}|$, with \subpathVessel as presented in \Cref{eq:pathFromSubpaths}, can be defined as the interpolated distance of the sampled points, computed by summing the Euclidean distances between each pair of points. Namely, for \lengthSubpath{i} sampled points, the length is computed as follows:
\begin{equation}\label{eq:lengthSubpath}
|\subpathVessel_{i}| = \sum_{j = 1}^{\lengthSubpath{i}-1} \sqrt{(\pathX{j+1} - \pathX{j})^2 + (\pathY{j+1} - \pathY{j})^2}
\end{equation}

The fitness function for instability, \fitnessUnstable, is calculated by dividing the approximated length of the sub-paths (provided in \Cref{eq:lengthSubpath}) by the Euclidean distance between the corresponding waypoints. This normalization ensures that waypoints placed farther apart do not receive higher instability scores simply because of their distance. If \vessel fails to reach the target waypoint at \waypointGenericIndex{i}, the path is categorized as ``not successful'', and the fitness is assigned a constant penalty value $C_{\mathrm{fail}}$. Thus, the fitness function that must be maximized is defined as follows in \Cref{eq:fitnessUnstable} for waypoint number $i$:
\begin{equation}\label{eq:fitnessUnstable}
\fitnessUnstable(\setWaypointsModIndex{i}) =
\begin{cases}
\displaystyle
\frac{1}{i-1}
\sum_{j = 2}^{i}
\frac{
|\subpathVessel_{j}|
}{
\sqrt{
(\searchValue_{x,j-1} - \searchValue_{x,j})^2 
+ (\searchValue_{y,j-1} - \searchValue_{y,j})^2
}
},
& \text{if path is successful}, \\[1.2em]
C_{\mathrm{fail}}, & \text{if path is not successful}.
\end{cases}
\end{equation}

\subsubsection{Early stopping}\label{subsubsec:earlyStopping}
We define a sub-path as unsuccessful (i.e. \missingPath) if the vessel does not reach the goal waypoint, $\waypointEnd$, within the simulation budget. Since the budget is large, simulations may continue even when the trajectory is clearly diverging, leading to unnecessarily high computational costs. To address this, we introduce a mechanism that operates during the simulation.

Let \samplingFreq denote the number of simulation steps between each recorded sampling point. The stopping criterion is evaluated only at these sampled positions, indexed by $s$, rather than at every simulation step.
For each sampled position $(\pathX{s}, \pathY{s})$, the distance to $\waypointEnd$ is defined as
\begin{equation}
d_{\waypointEnd}(s) =
\left\lVert (\pathX{s}, \pathY{s}) - \waypointEnd \right\rVert
\label{eq:distanceToGoal}
\end{equation}

After each \samplingFreq number of simulation steps, the corresponding $d_{\waypointEnd}$ is calculated and added to a list of calculated distances $\mathit{D}_{\waypointEnd}$. 
Let \LengthWindow denote the number of most recent sampled distances used in the stopping criterion. The simulation is terminated early if the distance to $\waypointEnd$ is strictly increasing over the last \LengthWindow sampled positions, i.e.,
\begin{equation}
\text{stop evaluation}
\iff
D_{\waypointEnd}(l-1) < D_{\waypointEnd}(l)
\quad
\forall l \in \{s-\LengthWindow+2,\dots,s\},
\label{eq:earlyStoppingCompact}
\end{equation}
for $s \geq \LengthWindow$.

If \Cref{eq:earlyStoppingCompact} is satisfied, the simulation is stopped and the corresponding sub-path is treated as unsuccessful. Otherwise, the simulation continues until $\waypointEnd$ is reached successfully or the simulation budget is exhausted.

\begin{figure}
\centering
\begin{subfigure}[b]{\textwidth}
\centering
\includegraphics[width=0.7\linewidth]{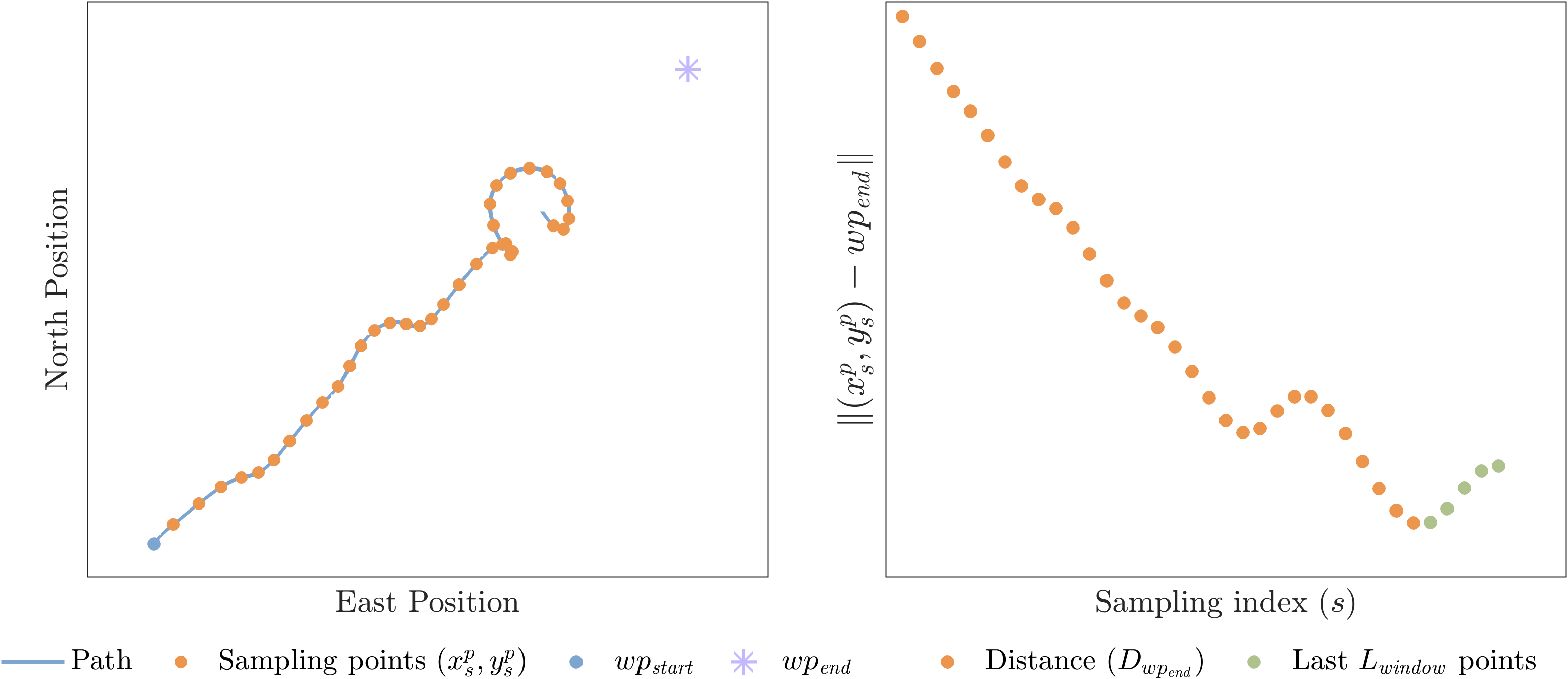}
\caption{Illustration of a sub-path that is stopped early due to the path navigating from \waypointEnd}
\label{fig:earlyStopping_missingPath}
\end{subfigure}

\begin{subfigure}[b]{\textwidth}
\centering
\includegraphics[width=0.7\linewidth]{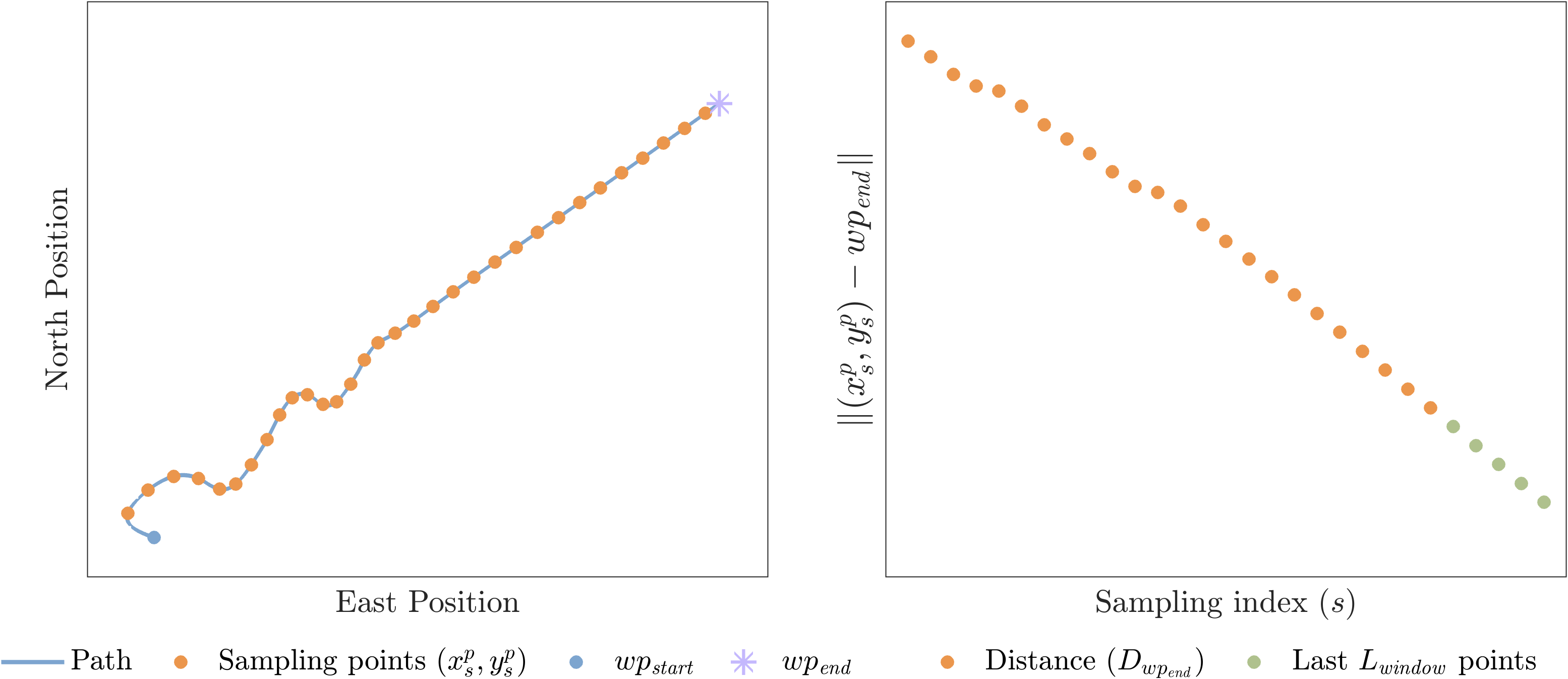}
\caption{Illustration of a path that is not stopped early}
\label{fig:earlyStopping_nonMissingPath}
\end{subfigure}

\caption{Illustration of two paths that are stopped and not stopped early with the early stopping mechanism. The orange circles in the left plot indicate the sampling locations. The orange circle on the right indicates the corresponding points' distance from \waypointEnd, as indicated by the y-axis. The green circles indicate the last $L$ distance measurements, which are used to determine whether the simulation should stop.}
\label{fig:earlyStoppingDiscription}
\end{figure}

\Cref{fig:earlyStoppingDiscription} illustrates the behavior of the stopping criterion. In \Cref{fig:earlyStopping_missingPath}, the trajectory is terminated early because the sampled distances indicate sustained divergence from $\waypointEnd$. In contrast, \Cref{fig:earlyStopping_nonMissingPath} shows a trajectory that is not stopped, although it exhibits local unstabilties, since the stopping criterion is not satisfied.

\subsection{Selection strategy}\label{subsec:selectionMethods}
The choice of the starting waypoint, \waypointStart, is a critical step in the incremental search process, as it dictates the initial state for the subsequent search iteration. This starting point is selected from the Pareto front, based on all individuals of the previous search, \waypointGenericIndex{i-1}, and defines the origin of simulation for \vessel. Consequently, the sequence of previously found waypoints, \setWaypointsModIndex{i-1}, directly influences the search for \waypointGenericIndex{i}. This dependency, illustrated in \Cref{fig:chromosonePathIllustration}, models how the vessel \vessel adapts its trajectory based on prior navigation segments; even when the shared previous waypoints are used, different selections of \waypointGenericIndex{i-1} result in distinct \subpathVessel segments. 

The selection process considers only the points that \vessel successfully reached during the simulation. Therefore, \waypointStart is exclusively chosen from individuals that reach \waypointGenericIndex{i-1} (i.e., not \missingPath waypoints). 

We propose five selection methods based on the Pareto front of the objectives: \KneeSel, \RandomSel, \MaxInstabilitySel, \MinDiffWP, and \KmeansSel. The distribution of these selection points across the objective space is visualized in \Cref{fig:selectionMethodsPareotFront}. These methods are:

\begin{figure}[!tb]
\centering
\begin{subfigure}[b]{0.45\columnwidth}
\centering
\includegraphics[width=\textwidth]{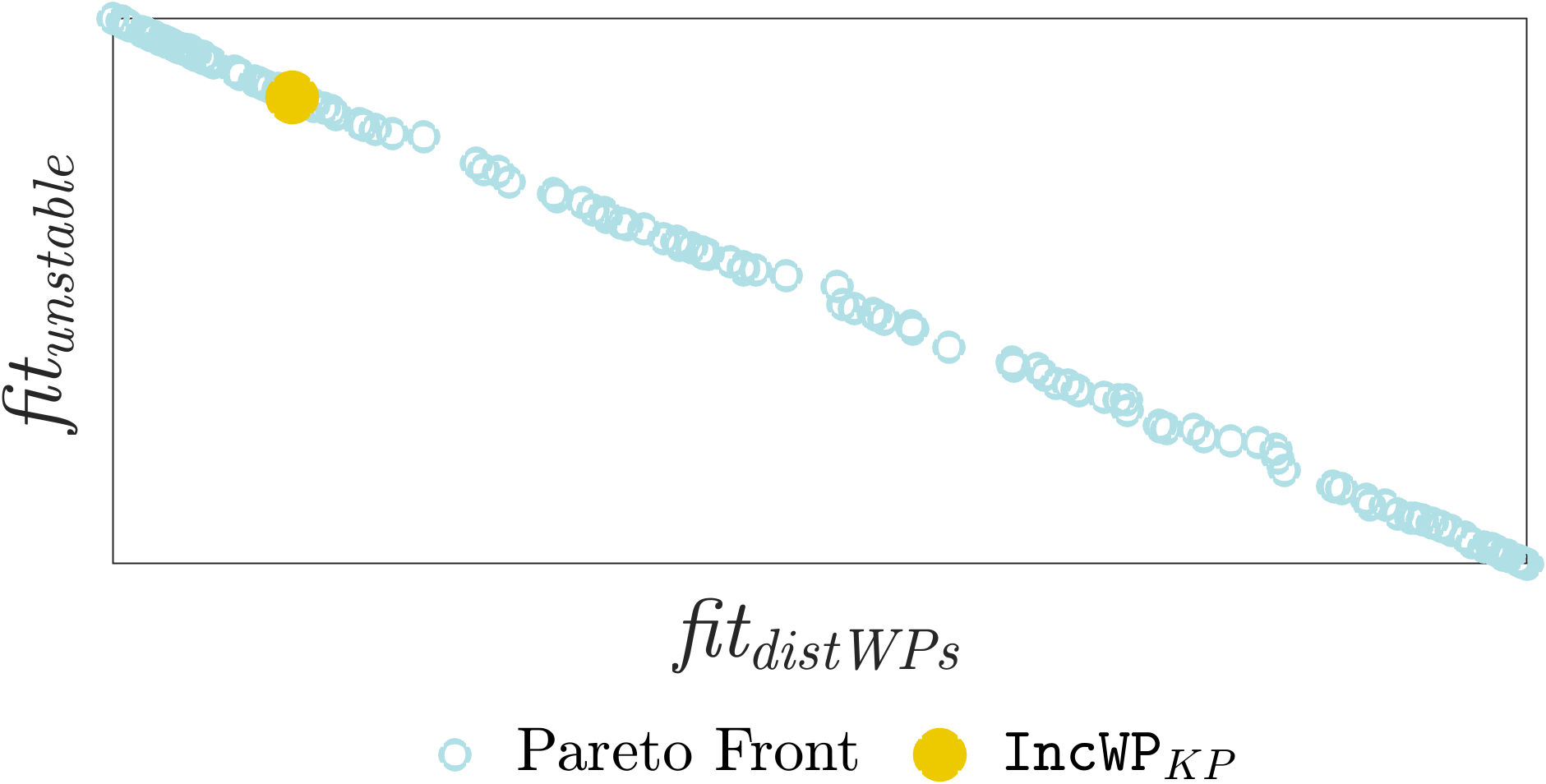}
\caption{\KneeSel selected \waypointStart in filed inn yellow circle.}
\label{fig:selectionMethodKnee}
\end{subfigure}
\hfill
\begin{subfigure}[b]{0.45\columnwidth}
\centering
\includegraphics[width=\textwidth]{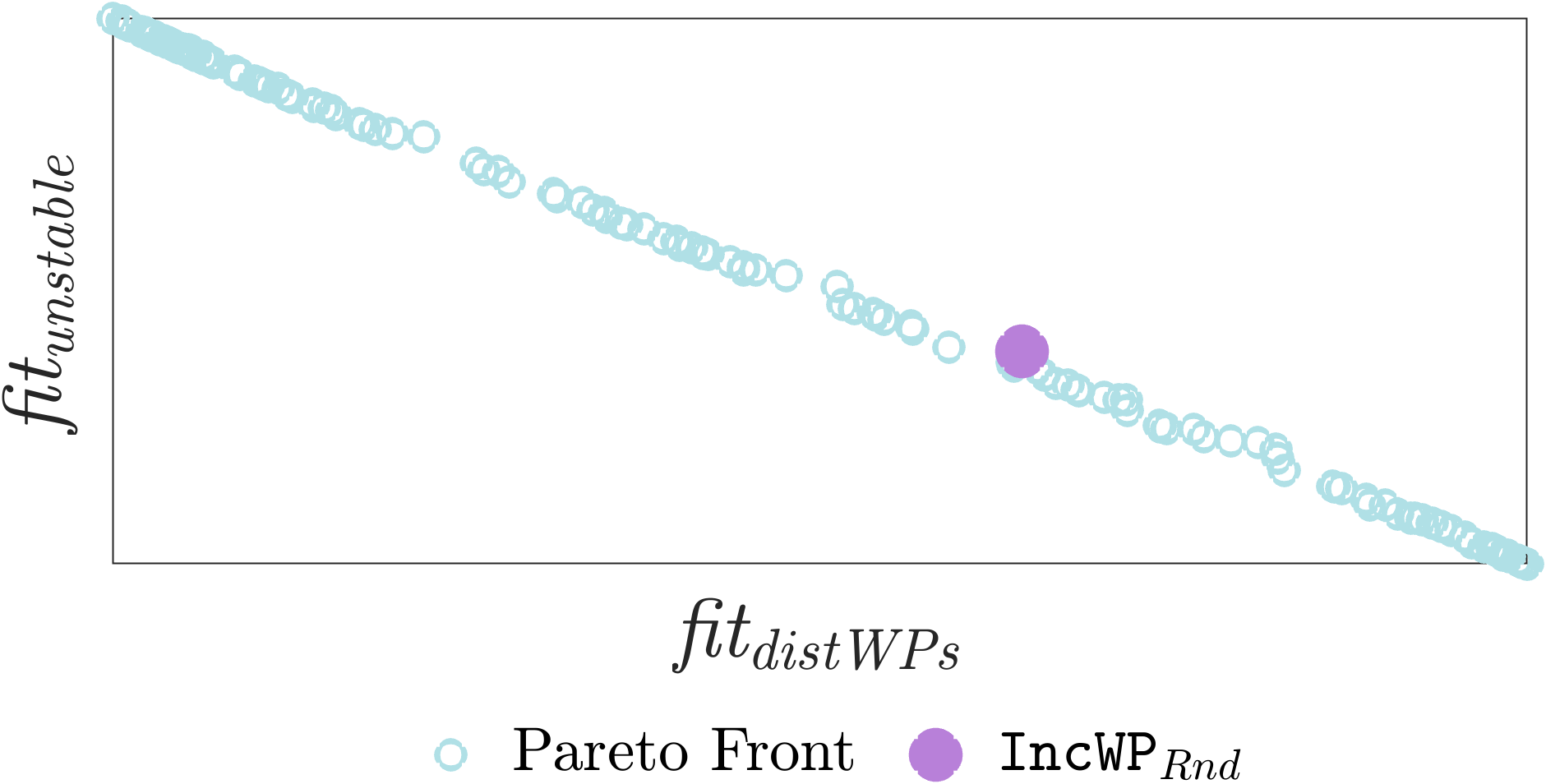}
\caption{\RandomSel selected \waypointStart in filed inn purple circle.}
\label{fig:selectionMethodSRnd}
\end{subfigure}
\hfill
\begin{subfigure}[b]{0.45\columnwidth}
\centering
\includegraphics[width=\textwidth]{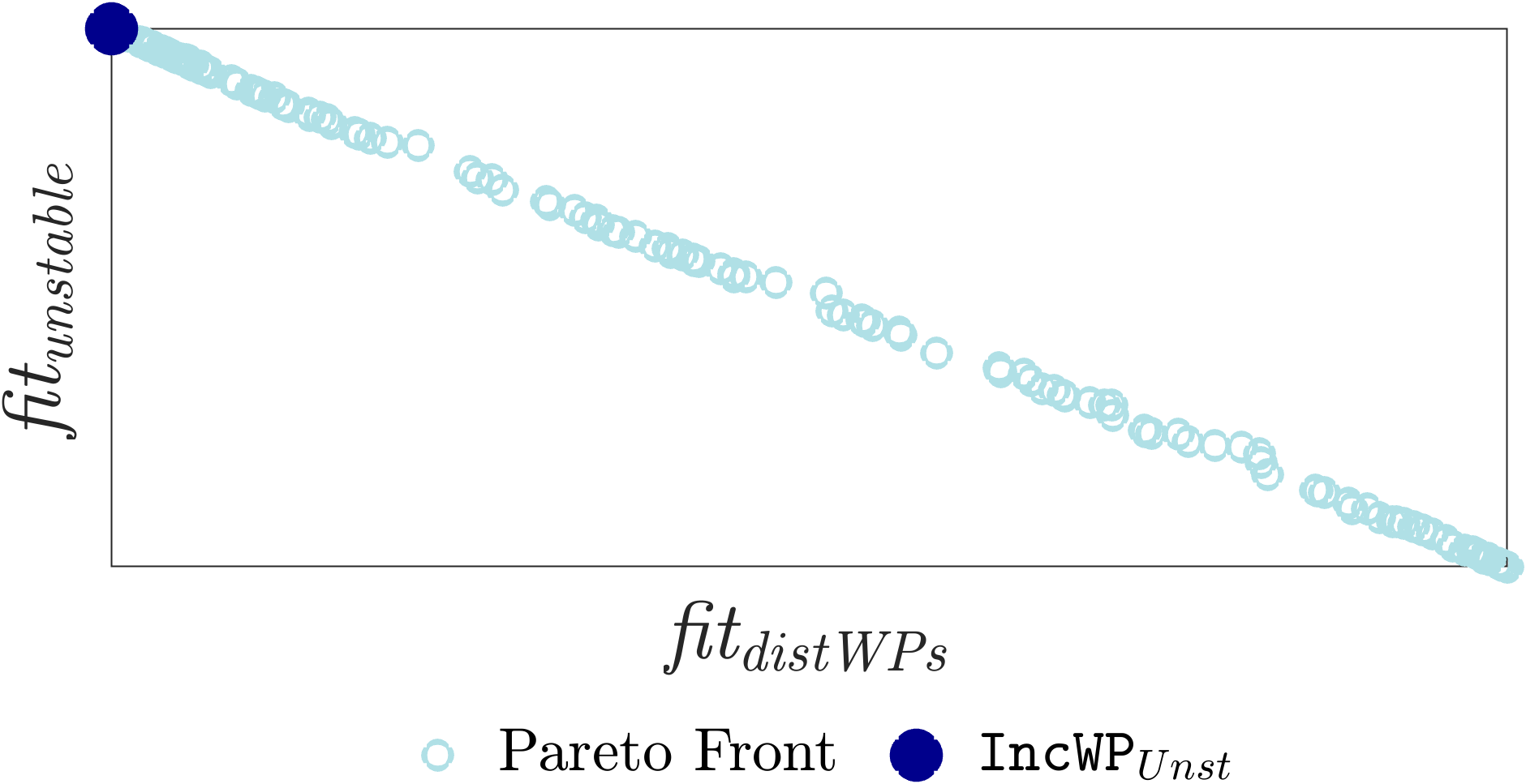}
\caption{\MaxInstabilitySel selected \waypointStart in filed inn dark blue circle.}
\label{fig:selectionMethodMax}
\end{subfigure}
\hfill
\begin{subfigure}[b]{0.45\columnwidth}
\centering
\includegraphics[width=\textwidth]{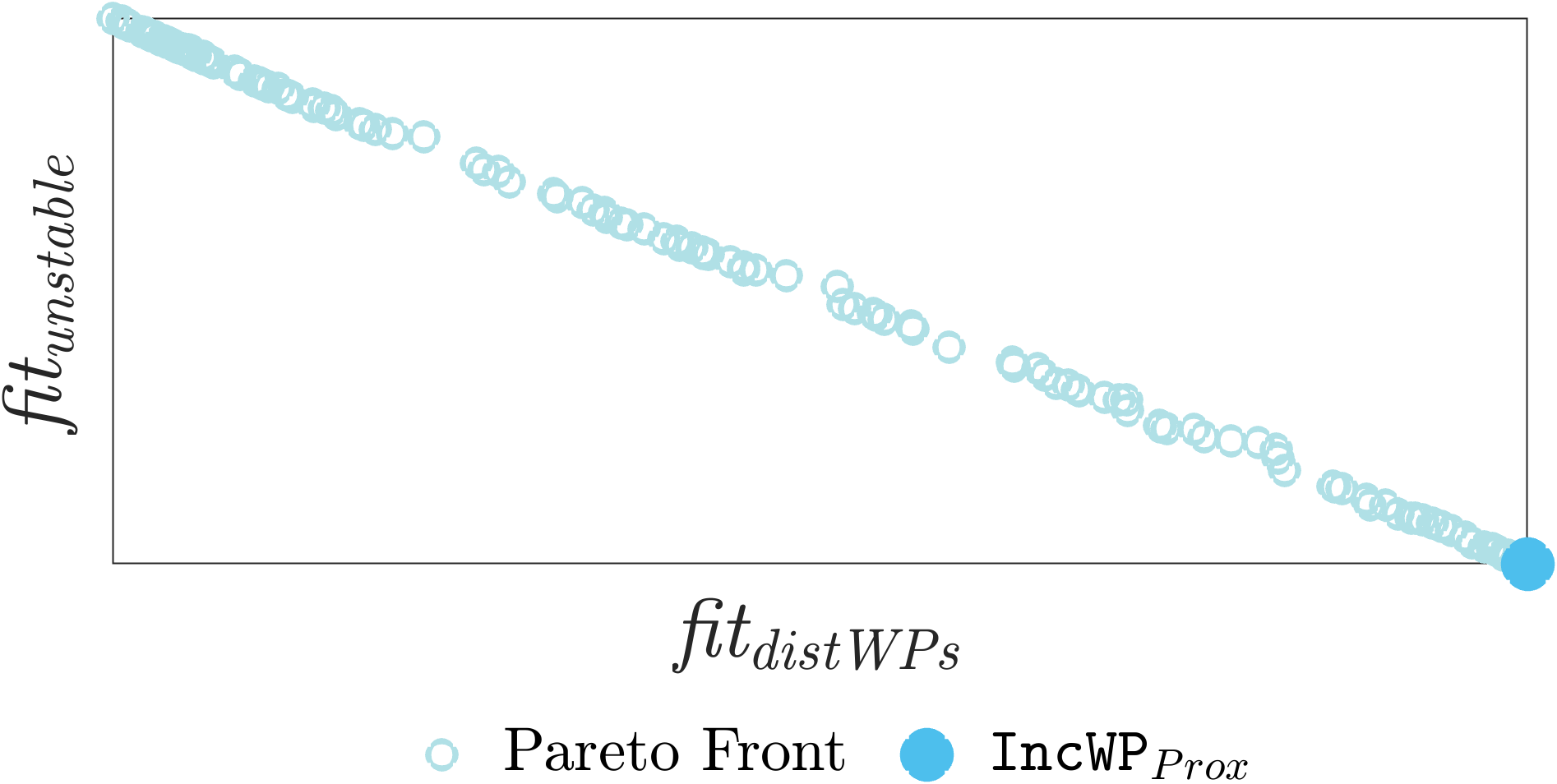}
\caption{\MinDiffWP selected \waypointStart in filed inn light blue circle.}
\label{fig:selectionMethodMin}
\end{subfigure}
\hfill
\begin{subfigure}[b]{0.45\columnwidth}
\centering
\includegraphics[width=\textwidth]{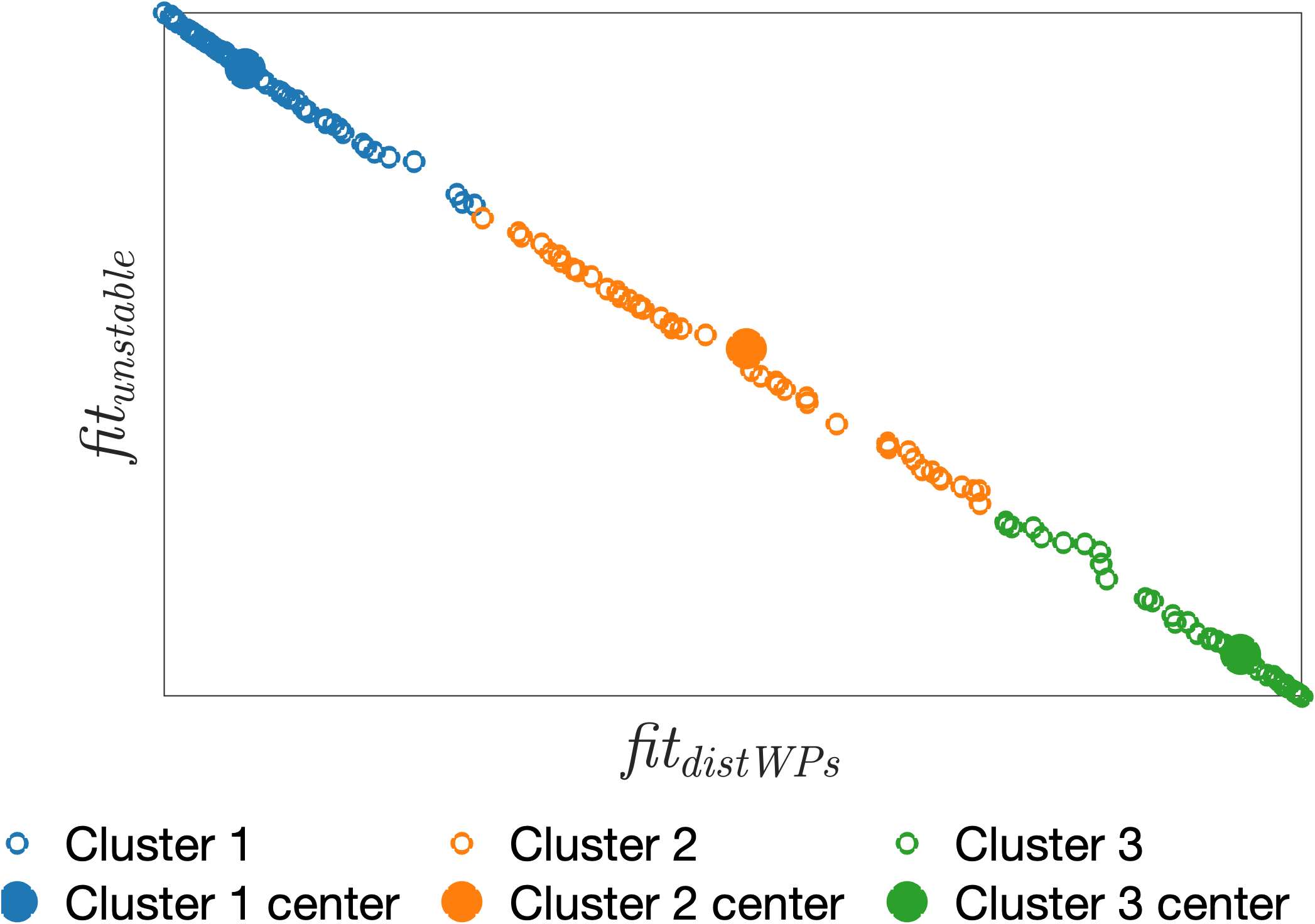}
\caption{\KmeansSel selected $k$ \waypointStart (cluster centers) are indicated by filled in circles.}
\label{fig:selectionMethodKmeans}
\end{subfigure}
\caption{Illustration of how the different selection methods for \approach select the next \waypointStart based on the Pareto Front. The plot shows an example of a Pareto Front distribution (unfilled circles), and the selected individual (filled in circles) is marked for each approach variation.}
\label{fig:selectionMethodsPareotFront}
\end{figure}

 \subsubsection{\KneeSel{} --- Knee Point Selection. } \KneeSel identifies the ``knee'' of the Pareto front, i.e., the individual that represents the best compromise between the objectives~\cite{8477915}: The point where a small improvement in one objective would require a significant degradation in the other. In \Cref{fig:selectionMethodKnee}, this selection is represented by a yellow circle.

\subsubsection{\RandomSel{} -- Random Selection. }
The random selection method selects an individual at random from the Pareto front. \Cref{fig:selectionMethodSRnd} shows how \RandomSel selects from the Pareto Front as a purple circle.

\subsubsection{\MaxInstabilitySel{} -- Max Path Length Selection. }
To prioritize the discovery of failure modes, \MaxInstabilitySel selects the individual with the highest value for the second objective, \fitnessUnstable. This identifies the most unstable path in the current population. In \Cref{fig:selectionMethodMax}, this selection is represented by a dark blue circle.

\subsubsection{\MinDiffWP{} -- Minimal Change to \waypointGeneric. }
The \MinDiffWP method prioritizes the most realistic waypoints by selecting the individual on the Pareto front that minimizes the first objective, \fitnessDistWPs. This approach is based on the premise that the probability of a waypoint being realistic decreases as its distance from \waypointOrig increases. By selecting the individual closest to the original \waypointGeneric, \MinDiffWP identifies the most realistic waypoint modification for execution by \vessel, as illustrated by the light blue circle in \Cref{fig:selectionMethodMin}.

\subsubsection{\KmeansSel{} -- Multiple Selection Points with k-Means. }
To enhance search diversity and avoid premature convergence to a single region of the Pareto front, we employ a multi-start strategy using $k$-means clustering. Unlike single-point selection methods that pick only one individual to start the next search iteration, \KmeansSel identifies $k$ distinct starting waypoints to explore multiple areas of the search space simultaneously. 

The selection process begins by partitioning the fitness values of the Pareto-optimal individuals into $k$ distinct clusters, choosing the individual closest to each cluster centroid as a new starting waypoint, $\waypointStart_c$. \Cref{fig:selectionMethodKmeans} visualizes this process, where the filled circles represent the selected individuals. Since this approach initiates multiple search paths, its execution differs slightly from that of Algorithm~\ref{alg:algorithmFlow}. Instead of updating a single waypoint at each iteration, Algorithm~\ref{alg:algorithmFlowKmeans} introduces a loop to process each of the $k$ selected starting waypoints independently. For each $\waypointStart_c$, a separate sub-population is initialized and its simulation is executed independently (Line~\ref{algline:kMeanNavigate}). At the end of the algorithm, the results from all paths are combined to select the next set of starting points.


\begin{algorithm}[!tb]
\setcounter{AlgoLine}{\getrefnumber{algline:updateParams}-2} 
\caption{\approach - changes for \KmeansSel}\label{alg:algorithmFlowKmeans}
\BlankLine

\dots \tcp*[l]{Logic follows lines 1--\ref{algline:initArchives} in Alg.~\ref{alg:algorithmFlow}}
\For {$c \gets 1$ \KwTo k}{ 
$\mathcal{P}^{(g)} \gets \text{Initialize\_population}(\waypointEnd)$ \tcp*[r]{Initialize for each search }

\vspace{1mm}

\While{budget is not exceeded}{ 


$\mathbf{SP}^{(g)} \gets \text{Simulate\_population} $ ($\waypointStart_c$, $\mathbf{P}^{(g)})$ \label{algline:kMeanNavigate}\; 

\dots \tcp*[r]{Logic follows lines!\ref{algline:fitness}--\ref{algline:updateGenCounter} in Alg.~\ref{alg:algorithmFlow}}
}
}
\vspace{1mm}
$\waypointStart_1, \dots, \waypointStart_k$ $\gets$ $\text{Select\_waypoint}(\mathcal{P}, \mathcal{F})$ \tcp*[r]{Return k number of \waypointStart}
\end{algorithm}

\section{Empirical Evaluation Design}\label{sec:experimentDesign}

\subsection{Research Questions}\label{subsec:researchQuestions}
We aim to study the effectiveness of \approach (with its five different selection methods) and compare it to two baselines. The baselines consist of a full set of waypoints approach, (i.e., \fullWptSearch introduced by \citet{searchVesselsGECCO2025}), and a simple baseline, i.e, Random Search (\RandomSearch). Moreover, we aim to study the characteristics of the paths generated by each selection method. Consequently, we would like to answer the following research questions (RQs):

\textbf{RQ0: Does our proposed approach perform better than a simple baseline? }
This RQ serves as a sanity check to determine whether \approach outperforms a simple baseline, specifically \RandomSearch. To address this, we compare the approaches' effectiveness using the Hypervolume (HV) metric, which quantifies the quality of the solutions they generate. 

\textbf{RQ1: Is \approach more efficient and effective than a full \setWaypointsGeneric approach?}
This RQ investigates whether performing an incremental search improves efficiency and effectiveness compared to searching the entire set of waypoints \setWaypointsGeneric at once. To address this, we compare \fullWptSearch against each variant of \approach. We assess efficiency by comparing execution times and evaluate effectiveness using the HV metric. 
Furthermore, we measure the proximity of the solutions to \setWaypointsOrig using distance metrics.

\textbf{RQ2: How do the selection variants of \approach affect efficiency, effectiveness, and diversity?}
This RQ investigates how the different selection methods within \approach affect the overall performance of the search. We evaluate efficiency by measuring execution time and assessing effectiveness using the HV metric. We also measure the proximity of solutions to \setWaypointsOrig using distance metrics. Finally, we evaluate the structural diversity and uniqueness of the generated \waypointGeneric by using spatial clustering metrics to compare the different variants.

\subsection{Setup and Execution} \label{subsec:setup}
\subsubsection{Case studies}\label{subsec:caseStudy}
To evaluate \approach, we selected the Marine Systems Simulator (MSS) toolbox, which is designed in Matlab/Simulink to implement mathematical models of marine systems~\cite{MSSsimulator, perez2006overview}. MSS integrates various toolboxes to provide a comprehensive platform simulating different vessels. The simulator enables users to simulate scenarios such as dynamic positioning, autopilot design, and other marine operations. The simulator's modular structure provides flexibility in implementation, making it a practical tool for testing and rapid prototyping of AVs, given that doing so on a real AV is expensive. MSS has been used in previous work to simulate ships~\cite{RAMBECH2025243}, generate data for analysis~\cite{DARUS-2905_2022}, and testing marine operations~\cite{wang2021parameter}. 

Due to the simulators' implementation flexibility, we adapted the simulation script to save the simulation state, enabling incremental search by restarting from a given point without rerunning the previous simulation. Moreover, we added the early stopping mechanism described in \Cref{subsubsec:earlyStopping}, which, in short, reduces unnecessary simulation computation and time. Together, these adaptations make the simulation more flexible (in terms of where to start) and reduce the required simulation time. 

Our case studies feature three AVs, covering both underwater and overwater scenarios with varying environments and a set of initial waypoints, \setWaypointsOrig. Specifically, the selected AVs are the waypoint-guided AVs provided in MSS: one overwater tanker system, \mariner, and two underwater AVs, \resmus and \nspauv. The number of waypoints in \setWaypointsOrig (i.e, \numWaypoints) is 6 for \mariner, and 7 for \resmus and \nspauv as presented in \Cref{tab:parameterValues}.

\subsubsection{Search algorithms} \label{subsec:search_alg}
In this work, we use seven approaches, two of which serve as baselines. The approaches consist of: 
\begin{inparaenum}[(i)]
\item \approach: Our proposed incremental search with five different selection methods (\KneeSel, \RandomSel, \MinDiffWP, \MaxInstabilitySel and \KmeansSel), each described in \Cref{subsec:selectionMethods},
\item \RandomSearch: Incremental search that randomly generates points with a random selection method, 
\item \fullWptSearch for searching the complete \setWaypointsGeneric, based on the work in~\cite{searchVesselsGECCO2025}.
\end{inparaenum}

\fullWptSearch searches the entire set of waypoints, i.e \setWaypointsGeneric. Here, \searchValue represents the coordinates of the \setWaypointsGeneric, as described in~\cite{searchVesselsGECCO2025}. This approach searches for the entire set of waypoints at once and uses the same fitness functions as described in \Cref{subsec:objectiveFunc}. To guarantee a fair comparison, the number of fitness evaluations is equal across \approach, \fullWptSearch, and \RandomSearch. \approach and \RandomSearch follow the same design for the early stopping mechanism (see \Cref{subsubsec:earlyStopping}). For \fullWptSearch, early stopping is also implemented, where, during simulation, it tracks the current targeted \waypointGeneric and updates it when the vessel reaches the waypoint.

The evolutionary multi-objective NSGA-II is used in both \approach and \fullWptSearch, with the PlatEMO implementation~\cite{PlatEMO}. We employ classical binary crossover and polynomial mutation operators adapted to the problem-specific constraints. For \fullWptSearch, the search values are a set of coordinate points; therefore, the search operators are designed not to split waypoints, as described in~\cite{searchVesselsGECCO2025}.

We replaced the default population generation of PlatEMO with the seeding strategies inside NSGA-II. \citet{searchVesselsGECCO2025} indicates that using an initial population consisting of half randomly generated individuals and half seeded individuals has the most promising effect on the waypoints found in the search. For \fullWptSearch, we utilize this initial population strategy. For \approach, we adapted the same strategy to generate the initial population for each waypoint search, i.e., the initial individuals for a single waypoint.

\subsubsection{Parameter Settings}
By following the guide of~\citet{ArcuriICSE11}, each variation of \approach, \fullWptSearch, and \RandomSearch was run 30 times to account for the randomness of the search algorithms. Given that there are five selection methods (\KneeSel, \RandomSel, \MinDiffWP, \MaxInstabilitySel, and \KmeansSel) and two approaches for comparison (\RandomSearch and \fullWptSearch), in total, we conducted 210 runs for each case of the three studies.

Due to the long execution time of the MSS simulator, even with the early stopping described in \Cref{subsubsec:earlyStopping}, we chose to utilize the parameter settings that were utilized in~\cite{searchVesselsGECCO2025}. The population size was set to 10, with a maximum of \num{10000} fitness evaluations.

Due to the long execution time of the MSS simulator, even with the early stopping described in \Cref{subsubsec:earlyStopping}, we chose to utilize the parameter settings that were utilized in~\cite{searchVesselsGECCO2025}. The number of generations, and therefore the total number of individuals, depends on the population size, the maximum number of fitness evaluations (\maxEval), and the number of waypoints (\numWaypoints). The population size was set to 10, with \maxEval set to \num{10000}. As mentioned in \Cref{subsec:search_alg}, \fullWptSearch uses the entire \setWaypointsGeneric as the search variables, whereas the incremental approaches use each \waypointGeneric as a search variable, providing $\numWaypoints-1$ individual search variables. Therefore, the number of individuals per incremental search differs between \fullWptSearch and the incremental approaches. For the incremental approach that uses $k$-means to select the initial waypoints, \KmeansSel, the number of individuals also depends on the number of clusters. \Cref{eq:numInd} provides the number of individuals for each approach, where \fullWptSearch is provided for the full \setWaypointsGeneric search and the others are for the incremental searches, and $k$ refers to the number of clusters. 
\begin{equation}\label{eq:numInd}
\texttt{Number of individuals} =
\begin{cases}
\displaystyle
\text{\maxEval}, & \text{\fullWptSearch}, \\[1.2em]
\frac{\text{\maxEval}}{\numWaypoints-1},
& \text{\approach \& \RandomSearch}, \\[1.2em]
k \times \frac{\text{\maxEval}}{1+((\numWaypoints-2) \times k)}, & \KmeansSel.
\end{cases}
\end{equation}
The number of individuals for each incremental search is rounded to the nearest population size. For \KmeansSel, the number of clusters ($k$) is 1 for the first waypoint (\waypointGenericIndex{2}) and 3 for the following waypoints. 

The mutation and crossover operators were used with default settings from PlatEMO. Specifically, the probability of crossover and the expectation of the number of mutated variables were both set to 1, whereas the distribution index of crossover and mutation were both set to 20.

For the early stopping detection (see \Cref{subsubsec:earlyStopping}), we performed a preliminary analysis of the behavior of a \missingPath, and ended up with sampling every \num{100} sampling points and comparing the last \num{10} measurements to determine if the simulation should be stopped or not.

The hyperparameter \deltaSearchSpace that defines the search space (see \Cref{subsec:solutionencoding}) was set to 400 and 150 for the overwater AV and underwater AVs, respectively. These values were set based on the AVs' characteristics, such as AV length and original distance between waypoints.

A summary of the parameter values is presented in \Cref{tab:parameterValues}, covering the case studies and search parameters.
\begin{table}[!tb]
\centering
\caption{Parameter values}
\label{tab:parameterValues}
\begin{tabular}{llll}
\toprule
Parameter & \multicolumn{3}{c}{Parameter value} \\
\midrule
Evolutionary platform & \multicolumn{3}{l}{PlatEMO~\cite{PlatEMO}} \\
Probability of crossover & \multicolumn{3}{l}{1}\\
Expectation of the number of mutated variables & \multicolumn{3}{l}{1}\\
Distribution index of crossover & \multicolumn{3}{l}{20}\\
Distribution index of mutation & \multicolumn{3}{l}{20}\\
Population Size & \multicolumn{3}{l}{10}\\
\maxEval & \multicolumn{3}{l}{10000}\\
Early stopping sampling frequency \samplingFreq & \multicolumn{3}{l}{100}\\
Early stopping number of comparison points \LengthWindow & \multicolumn{3}{l}{10} \\
Number of experiments per approach & \multicolumn{3}{l}{30} \\

Simulator & \multicolumn{3}{l}{Marine Systems Simulator (MSS)~\cite{MSSsimulator}} \\

Vessels & \mariner & \resmus & \nspauv \\
\cline{2-4}
Search space \deltaSearchSpace & 400 & 150 &150 \\
Number of waypoints \numWaypoints & 6 & 7 & 7 \\
\bottomrule
\end{tabular}
\end{table}

\subsection{Evaluation Metrics} \label{subsec:evaluationmetrics}

We organize the evaluation metrics according to the Research Questions defined in \Cref{subsec:researchQuestions}. This structure allows us to explain the specific metrics used to evaluate the baselines and variations of \approach. We follow an incremental evaluation design; while foundation metrics are established in RQ0, we introduce additional metrics in RQ1 and RQ2 to further investigate the significance of the results and provide a more detailed analysis.

\subsubsection{Metric for RQ0: \RandomSearch baseline Comparison}\label{subsec:RQ0metrics}
The metric for RQ0 is selected to perform a sanity check of the proposed approach. The objective is to determine if the complexity of \approach is justified, or if a simple baseline like \RandomSearch is sufficient to explore the search space. To maintain this focus, we use a quality indicator as our metric for effectiveness and apply statistical tests to analyze the significance of these results. 

\textbf{Quality indicator:}
To assess the effectiveness of each approach, we employed the \textit{hypervolume} (HV) metric~\cite{ShangTEC2021} as our quality indicator. 
HV measures the volume of the objective space covered by the Pareto front with respect to a reference point, which is chosen based on the worst value observed across all approaches and experiments.
A higher HV value indicates better coverage and, thus, better performance and diversity of an approach.

\textbf{Statistical tests:}\label{subsec:eval_StatTests}
To compare the performance of the search approaches, we employed the Mann-Whitney U-test for statistical significance and Vargha Delaney \Atwelve to measure the effect size following the guide~\cite{ArcuriICSE11}. The Mann-Whitney U-test yields a p-value to assess whether there is a statistically significant difference between two approaches in terms of HV. We use the notation \leftarrowapproach to indicate that the first approach in the comparison is better than the second one, and \rightarrowapproach to indicate the opposite.

If the p-value is above the significance level \signLevel ($\signLevel = 0.05$ in this work), it means there is \textit{No statistically significant Difference} (\noDifference). Instead, if the p-value is below \signLevel, there is a statistically significant difference. In this case, we check the effect size \Atwelve that tells the probability that one algorithm outperforms the other: if $\Atwelve > 0.5$, it means that the first approach (\leftarrowapproach) is significantly better than the second; otherwise, if $\Atwelve < 0.5$, the second approach (\rightarrowapproach) is significantly better than the first approach. 

We also check the strength of the effect size following the classification in~\cite{mangiafico2016}: \neglibleStrength when \Atwelve $\in$ (0.44, 0.56), \smallStrength when \Atwelve $\in$ (0.34,0.44] or \Atwelve $\in$ [0.56,0.64), \mediumStrength when \Atwelve $\in$ (0.29,0.34] or \Atwelve $\in$ [0.64,0.71), and \largeStrength when \Atwelve $\in$ [0,0.29] or \Atwelve $\in$ [0.71, 1]. 

We compare the search conducted for each waypoint and for each case study, and we compare both baselines against each variation of \approach. This results in five comparisons for each \waypointGeneric for each baseline approach. Moreover, we compare all variations of \approach among themselves, yielding 21 comparisons for each \waypointGeneric. 
Due to the large number of comparisons, we used icons to improve the readability of the results. For the \textit{strengths of the evaluation}, we used the fill of a circle to indicate the level of strength with \neglibleStrength \Negligible, \smallStrength \SmallEffect, \mediumStrength \MediumEffect, and \largeStrength \LargeEffect. These relations of the statistical tests are presented in \Cref{tab:statisitcalRanges}.

\begin{table}[tb]
\centering
\caption{Classification of effect size strength based on \Atwelve ranges and corresponding visual notation.}
\begin{tabular}{l|lll}

\toprule
Strength & \multicolumn{2}{c}{\Atwelve range} & Icon\\
\midrule
\neglibleStrength & \multicolumn{2}{l}{(0.44, 0.56)} & \Negligible \\
\smallStrength & \multicolumn{2}{l}{(0.34,0.44] or $[$0.56,0.64)} & \SmallEffect \\
\mediumStrength & \multicolumn{2}{l}{(0.29,0.34$]$ or $[$0.64,0.71)} & \MediumEffect\\
\largeStrength & \multicolumn{2}{l}{$[$0,0.29$]$ or $[$0.71, 1$]$} & \LargeEffect\\
\bottomrule
\end{tabular}
\label{tab:statisitcalRanges}
\end{table}

\subsubsection{Metric for RQ1: Incremental vs. Full set of waypoints}\label{subsec:RQ1metrics}
The evaluation of RQ1 involves a more detailed comparison to determine the practical trade-offs between an incremental search strategy and searching the full set of waypoints. To maintain a consistent assessment of effectiveness, we utilized HV and statistical analysis as defined for RQ0 in \Cref{subsec:RQ0metrics}. However, to further investigate the significance of the incremental approach, we introduce additional metrics to measure efficiency and path proximity to \setWaypointsOrig. 

\textbf{Categorization of paths:}\label{subsubsec:cateogrizationOfPaths}
The sub-paths of \vessel can be categorized into three different types: \stablepath, \unstablepath, and \missingPath, by using the same categorization methods as in~\cite{searchVesselsGECCO2025}. When \vessel fails to reach the targeted waypoint, \waypointEnd, the corresponding path is considered \missingPath. If \vessel reaches the target waypoint, but the navigation exhibits some unstable, unwanted behavior, the corresponding path is considered \unstablepath. Otherwise, when \vessel reaches the target waypoint and the navigation is relatively smooth, the corresponding path is considered \stablepath. The different types of paths are exemplified in \Cref{fig:chromosonePathIllustration}, with $\hat{\subpathVessel}$, $\Tilde{\subpathVessel}$, and $\bar{\subpathVessel}$ as \stablepath, \unstablepath, and \missingPath path, respectively.

\textbf{Execution Time:} \label{subsubsec:evalTime}
One aim of the proposed approach is to detect errors earlier; therefore, an important metric is the time required by the different approaches to detect navigation errors, as well as the overall runtime. For the incremental approaches, the computational time after each incremental search (i.e., after each \waypointGeneric) is available. For \fullWptSearch, since the simulation is the entire \setWaypointsGeneric, only the time after the simulation of the entire \setWaypointsGeneric is available. The execution time analysis can be divided into two parts: 
\begin{inparaenum}
\item Overall execution time for each waypoint and the \setWaypointsGeneric, and
\item Average computational time to detect the first instance of undesired navigation behavior (i.e, \missingPath and \unstablepath paths) 
\end{inparaenum}


\textbf{Evaluation of path type distribution:} \label{subsubsec:evalCategorizationOfPaths}
To evaluate the search exploration diversity of each approach, we analyze the distribution of the identified path types across all waypoints for each case study. The metric calculates the percentage of generated individuals that lead to a given path type. A high percentage of a particular path type indicates that the approach is guided towards that path type. By measuring the population composition, we can assess which approaches are most effective at uncovering undesired navigation behavior.

\subsubsection{Metric for RQ2: Variant Comparison and Diversity} \label{subsec:RQ2metrics}
The evaluation of RQ2 provides a comprehensive comparison across the different selection methods of \approach. To achieve this, we utilized all metrics introduced in the previous sections (\Cref{subsec:RQ0metrics,subsec:RQ1metrics}), including HV and statistical analysis for effectiveness, execution time for efficiency, and distance from \setWaypointsOrig for path proximity. To further investigate the structural significance of each variant, we introduce a metric focused on diversity and uniqueness.

\textbf{Spatial Diversity of waypoints points:}
A key motivation for the incremental approach is its focus on a single \waypointGeneric, which, in theory, ensures a more direct exploration of the parameter space. We use the number of clusters to evaluate the effect of the selection methods on diversity and uniqueness. The clusters are identified using the Density-Based Spatial Clustering of Applications with Noise (DBSCAN) algorithm. We configured the algorithm with $\epsilon = 5$ and a minimum cluster size equal to the population size. While these parameters significantly influence the clustering resolution, our preliminary sensitivity analysis showed that this configuration consistently yields the most realistic results in terms of the number of clusters. The analysis is performed across four categories: one for each of the three specific path types (\stablepath, \unstablepath, \missingPath), and one without splitting into path types.

\section{Results and Analyses}\label{sec:results}
\subsection{RQ0: Comparison with \RandomSearch}
This research question serves as a sanity check to determine whether the complexity of a guided evolutionary algorithm is required for this problem, or if a simple \RandomSearch baseline is sufficient. We investigate this by comparing the effectiveness of \approach against \RandomSearch using the metric and statistical analyses defined in \Cref{subsec:RQ0metrics}. 

\begin{figure}[t]
\centering
\begin{subfigure}[t]{\linewidth}
\includegraphics[width=\linewidth]{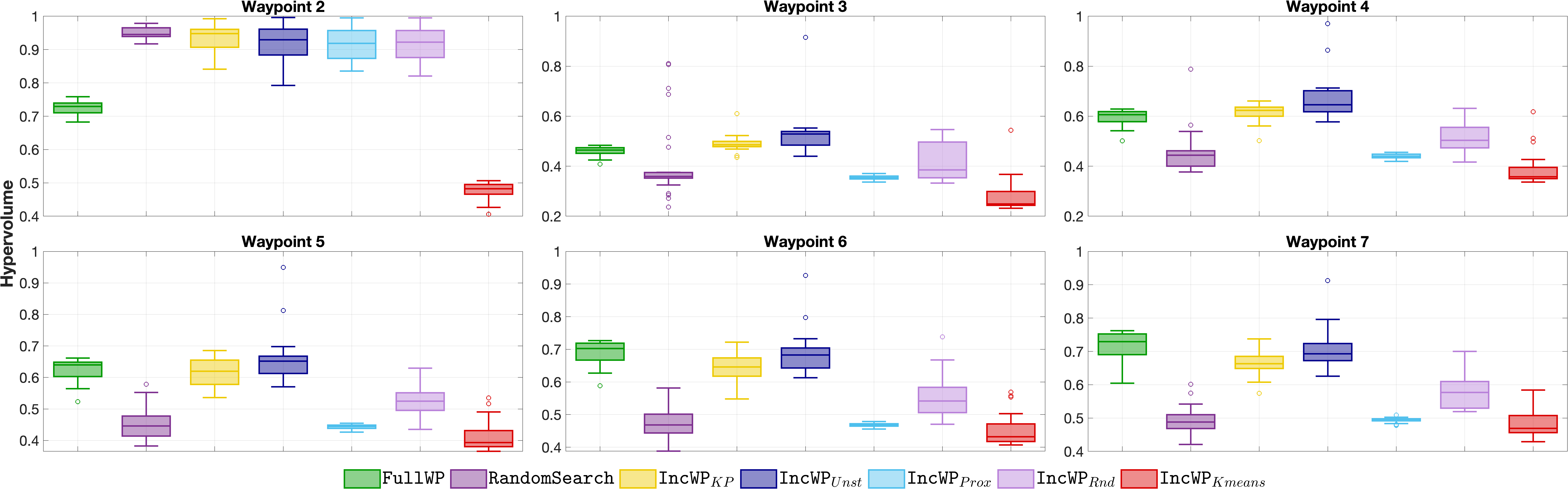}
\caption{\resmus: HV distribution for \waypointGenericIndex{2} to \waypointGenericIndex{7}.}
\label{fig:HVremus}
\end{subfigure}
\begin{subfigure}[t]{\linewidth}
\centering
\includegraphics[width=\linewidth]{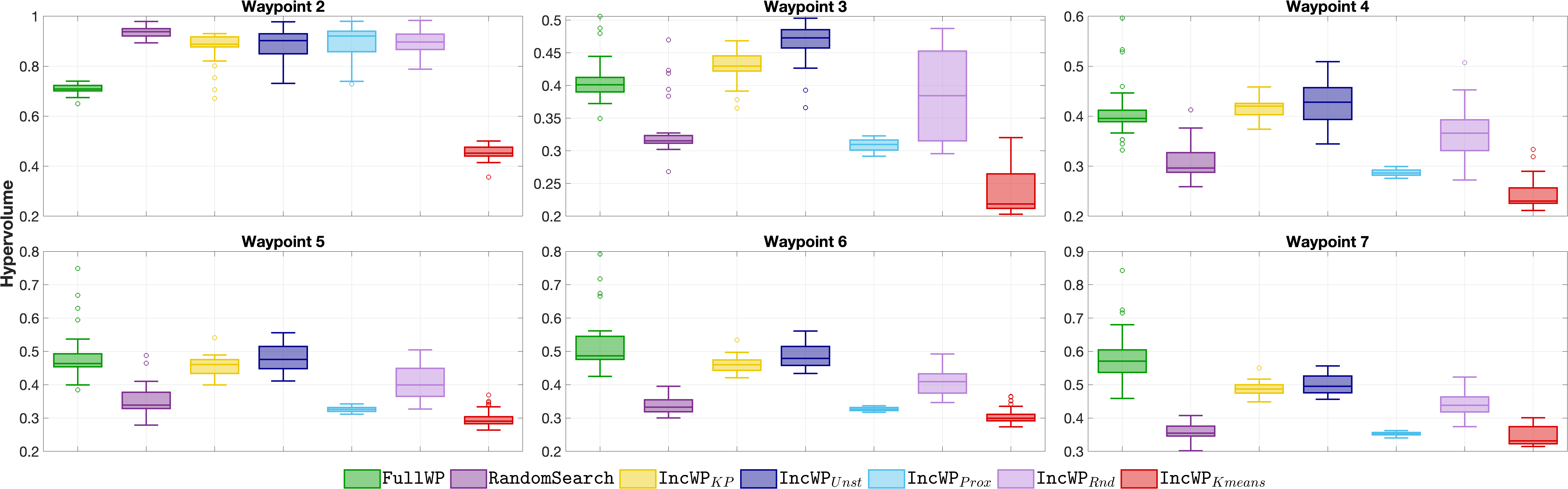}
\caption{\nspauv: HV distribution for \waypointGenericIndex{2} to \waypointGenericIndex{7}.}
\label{fig:HVnspauv}
\end{subfigure}
\begin{subfigure}[t]{\linewidth}
\centering
\includegraphics[width=\linewidth]{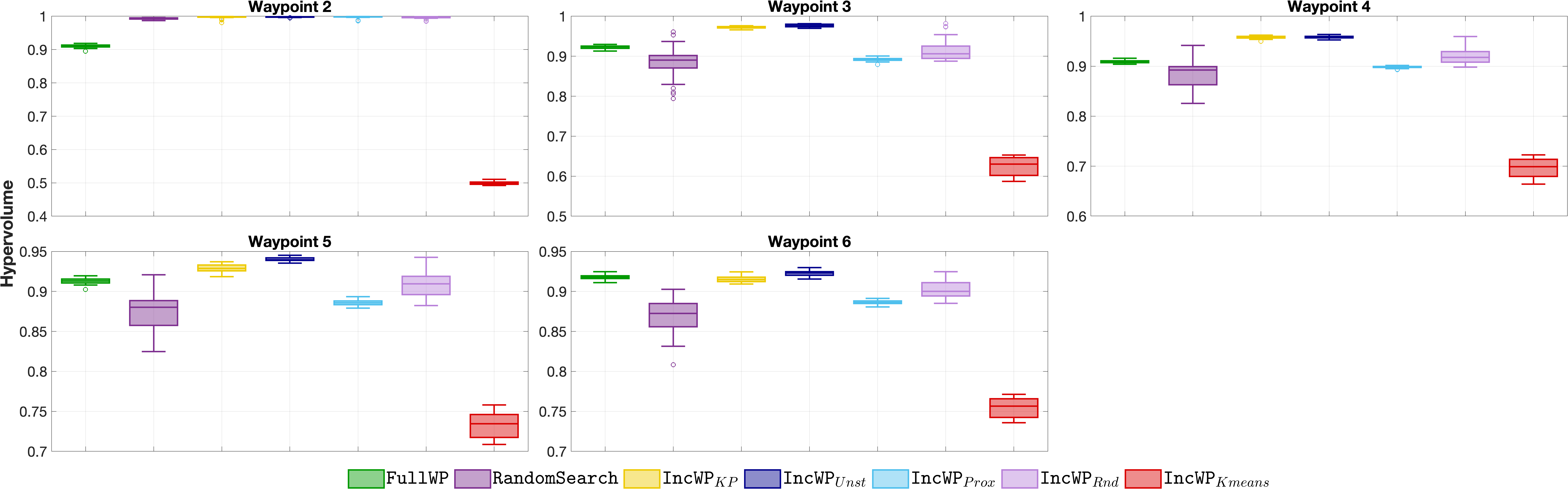}
\caption{\mariner: HV distribution for \waypointGenericIndex{2} to \waypointGenericIndex{6}.}
\label{fig:HVmariner}
\end{subfigure}
\label{fig:HVboxplots}
\caption{RQ0, RQ1, and RQ2: Hypervolume (HV) distribution performance across search approaches. Each subfigure represents the HV for each case study. In each subfigure, each subplot presents the corresponding HV for a specific \waypointGeneric. The boxplots illustrate the median, interquartile range, and outliers across the experiments. Higher HV indicates better performance. 
From left to right, color coding identifies: \fullWptSearch (green), \RandomSearch (dark purple), \KneeSel (yellow), \MaxInstabilitySel (dark blue), \minWPdist (light blue), \RandomSel (light purple), and \KmeansSel (red).}
\end{figure}

The distribution of HV across all waypoints and each case study is presented in \Cref{fig:HVremus,fig:HVnspauv,fig:HVmariner} The corresponding results of statistical analysis are summarized in \Cref{tab:StatisticalTestsRandom}, using the notation and significance level described in \Cref{subsec:RQ0metrics}. 
\begin{table}[t]
\centering
\caption{RQ0: Statistical comparison of hypervolume across vessels \resmus, \nspauv and \mariner. Each row compares \RandomSearch against the variations of \approach, for each waypoint. Results are based on the Mann-Whitney U test for statistical significance and Varga Delaney \Atwelve for effect size. The arrow direction indicates which approach performed significantly better. The fill of the circle represents the effect size magnitude (e.g., \smallStrength, \mediumStrength, and \largeStrength), while \noDifference indicates no statistically significant difference was found.}
\label{tab:StatisticalTestsRandom}
\footnotesize
\begin{tabular}{cllrrrrrr}
\toprule
\vessel & First Approach & Second Approach & \waypointGenericIndex{2} & \waypointGenericIndex{3} & \waypointGenericIndex{4} & \waypointGenericIndex{5} & \waypointGenericIndex{6} & \waypointGenericIndex{7} \\
\midrule
\multirow{5}{4em}{\resmus}  & \RandomSearch & \KneeSel & \noDifference & \rightarrowapproach\LargeEffect & \rightarrowapproach\LargeEffect & \rightarrowapproach\LargeEffect & \rightarrowapproach\LargeEffect & \rightarrowapproach\LargeEffect \\ 
& \RandomSearch & \MaxInstabilitySel & \leftarrowapproach\MediumEffect & \rightarrowapproach\LargeEffect & \rightarrowapproach\LargeEffect & \rightarrowapproach\LargeEffect & \rightarrowapproach\LargeEffect & \rightarrowapproach\LargeEffect \\ 
& \RandomSearch & \MinDiffWP & \leftarrowapproach\MediumEffect & \noDifference & \noDifference & \noDifference & \noDifference & \noDifference \\ 
& \RandomSearch & \RandomSel & \leftarrowapproach\MediumEffect & \noDifference & \rightarrowapproach\LargeEffect & \rightarrowapproach\LargeEffect & \rightarrowapproach\LargeEffect & \rightarrowapproach\LargeEffect \\ 
& \RandomSearch & \KmeansSel & \leftarrowapproach\LargeEffect & \leftarrowapproach\LargeEffect & \leftarrowapproach\LargeEffect & \leftarrowapproach\LargeEffect & \leftarrowapproach\MediumEffect & \noDifference 
\\
\midrule
\multirow{5}{4em}{\nspauv}  & \RandomSearch & \KneeSel & \leftarrowapproach\LargeEffect & \rightarrowapproach\LargeEffect & \rightarrowapproach\LargeEffect & \rightarrowapproach\LargeEffect & \rightarrowapproach\LargeEffect & \rightarrowapproach\LargeEffect \\ 
& \RandomSearch & \MaxInstabilitySel & \leftarrowapproach\LargeEffect & \rightarrowapproach\LargeEffect & \rightarrowapproach\LargeEffect & \rightarrowapproach\LargeEffect & \rightarrowapproach\LargeEffect & \rightarrowapproach\LargeEffect \\ 
& \RandomSearch & \MinDiffWP & \leftarrowapproach\MediumEffect & \leftarrowapproach\LargeEffect & \leftarrowapproach\LargeEffect & \leftarrowapproach\LargeEffect & \noDifference & \noDifference \\ 
& \RandomSearch & \RandomSel & \leftarrowapproach\LargeEffect & \rightarrowapproach\LargeEffect & \rightarrowapproach\LargeEffect & \rightarrowapproach\LargeEffect & \rightarrowapproach\LargeEffect & \rightarrowapproach\LargeEffect \\ 
& \RandomSearch & \KmeansSel & \leftarrowapproach\LargeEffect & \leftarrowapproach\LargeEffect & \leftarrowapproach\LargeEffect & \leftarrowapproach\LargeEffect & \leftarrowapproach\LargeEffect & \leftarrowapproach\MediumEffect 
\\
\midrule
\multirow{5}{4em}{\mariner}  & \RandomSearch & \KneeSel & \rightarrowapproach\LargeEffect & \rightarrowapproach\LargeEffect & \rightarrowapproach\LargeEffect & \rightarrowapproach\LargeEffect & \rightarrowapproach\LargeEffect \\ 
& \RandomSearch & \MaxInstabilitySel & \rightarrowapproach\LargeEffect & \rightarrowapproach\LargeEffect & \rightarrowapproach\LargeEffect & \rightarrowapproach\LargeEffect & \rightarrowapproach\LargeEffect \\ 
& \RandomSearch & \MinDiffWP & \rightarrowapproach\LargeEffect & \noDifference & \rightarrowapproach\MediumEffect & \rightarrowapproach\MediumEffect & \rightarrowapproach\LargeEffect \\ 
& \RandomSearch & \RandomSel & \rightarrowapproach\LargeEffect & \rightarrowapproach\LargeEffect & \rightarrowapproach\LargeEffect & \rightarrowapproach\LargeEffect & \rightarrowapproach\LargeEffect \\ 
& \RandomSearch & \KmeansSel & \leftarrowapproach\LargeEffect & \leftarrowapproach\LargeEffect & \leftarrowapproach\LargeEffect & \leftarrowapproach\LargeEffect & \leftarrowapproach\LargeEffect 
\\
\bottomrule
\end{tabular}
\end{table}

Across all vessels, \RandomSearch demonstrates competitive performance for the first waypoint (\waypointGenericIndex{2}). The statistical analysis confirms that for the first waypoint, \RandomSearch, frequently exhibits lower variance and a statistical advantage. This suggests that when the search is isolated to a single initial point without prior dependence, a simple random strategy is sufficient.

On the other hand, a clear performance difference emerges from \waypointGenericIndex{3} through the final waypoint. As the search progresses, the complexity increases due to dependencies on previously fixed waypoints. The limitations of a random strategy become apparent as it fails to navigate the increased complexity. In contrast, some variations of the proposed approach (\MaxInstabilitySel, \KneeSel, and \RandomSel) consistently outperform \RandomSearch with large effect sizes. This demonstrates the necessity of a guided evolutionary algorithm to manage the selection logic and guidance for a multi-waypoint trajectory.

However, the poor performance of the other approach variations (\KmeansSel and \MinDiffWP) indicates that not all variations are beneficial, highlighting the importance of the selection strategy. This is particularly apparent for \KmeansSel, which consistently underperforms the random baseline. A likely explanation is the budget fragmentation, in which incremental searches for this specific approach differ from those for other approaches. A more detailed comparative analysis of these individual variations is provided in RQ2.

\conclusion{\textbf{Conclusion for RQ0}: 
While a simple random baseline is effective for the isolated first waypoint, it fails to scale as the complexity of the waypoint search grows. There is a clear algorithmic necessity for a guided algorithm, like NSGA-II, to provide the required guidance and optimization quality as the complexity of the search increases.}

\subsection{RQ1: Comparison with \fullWptSearch}
This research question evaluates whether an incremental search strategy provides a viable alternative to searching the entire set of waypoints at once. 
We analyze the results by comparing \fullWptSearch against variants of \approach, using the metrics and statistical analysis defined in \Cref{subsec:RQ1metrics}. The results are presented starting with the statistical analysis of the HV, execution time, and finally path type distribution.

\subsubsection{Statistical Analysis of Hypervolume}
The boxplots of the HV distribution for each waypoint are illustrated in \Cref{fig:HVremus,fig:HVnspauv,fig:HVmariner}, for \resmus, \nspauv, and \mariner, respectively, while \Cref{tab:StatisticalTestsFull} presents the statistical tests for \fullWptSearch and \approach. 
\begin{table}[t]
\centering
\caption{RQ1: Statistical comparison of hypervolume across vessels \resmus, \nspauv and \mariner. Each row compares \fullWptSearch against the variations of \approach, for each waypoint. Results are based on the Mann-Whitney U test for statistical significance and Varga Delaney \Atwelve for effect size. The arrow direction indicates which approach performed significantly better. The fill of the circle represents the effect size magnitude (e.g., \smallStrength, \mediumStrength, and \largeStrength), while \noDifference indicates no statistically significant difference was found.}
\label{tab:StatisticalTestsFull}
\footnotesize
\begin{tabular}{cllrrrrrr}
\toprule
\vessel & First Approach & Second Approach & \waypointGenericIndex{2} & \waypointGenericIndex{3} & \waypointGenericIndex{4} & \waypointGenericIndex{5} & \waypointGenericIndex{6} & \waypointGenericIndex{7} \\
\midrule 

\multirow{5}{4em}{\resmus}  & \fullWptSearch & \KneeSel & \rightarrowapproach\LargeEffect & \rightarrowapproach\LargeEffect & \rightarrowapproach\MediumEffect & \noDifference & \leftarrowapproach\LargeEffect & \leftarrowapproach\LargeEffect \\ 
& \fullWptSearch & \MaxInstabilitySel & \rightarrowapproach\LargeEffect & \rightarrowapproach\LargeEffect & \rightarrowapproach\LargeEffect & \rightarrowapproach\MediumEffect & \noDifference & \leftarrowapproach\MediumEffect \\ 
& \fullWptSearch & \MinDiffWP & \rightarrowapproach\LargeEffect & \leftarrowapproach\LargeEffect & \leftarrowapproach\LargeEffect & \leftarrowapproach\LargeEffect & \leftarrowapproach\LargeEffect & \leftarrowapproach\LargeEffect \\ 
& \fullWptSearch & \RandomSel & \rightarrowapproach\LargeEffect & \leftarrowapproach\MediumEffect & \leftarrowapproach\LargeEffect & \leftarrowapproach\LargeEffect & \leftarrowapproach\LargeEffect & \leftarrowapproach\LargeEffect \\ 
& \fullWptSearch & \KmeansSel & \leftarrowapproach\LargeEffect & \leftarrowapproach\LargeEffect & \leftarrowapproach\LargeEffect & \leftarrowapproach\LargeEffect & \leftarrowapproach\LargeEffect & \leftarrowapproach\LargeEffect 
 \\
\midrule
\multirow{5}{4em}{\nspauv}  & \fullWptSearch & \KneeSel & \rightarrowapproach\LargeEffect & \rightarrowapproach\LargeEffect & \rightarrowapproach\MediumEffect & \noDifference & \leftarrowapproach\LargeEffect & \leftarrowapproach\LargeEffect \\ 
& \fullWptSearch & \MaxInstabilitySel & \rightarrowapproach\LargeEffect & \rightarrowapproach\LargeEffect & \rightarrowapproach\MediumEffect & \noDifference & \noDifference & \leftarrowapproach\LargeEffect \\ 
& \fullWptSearch & \MinDiffWP & \rightarrowapproach\LargeEffect & \leftarrowapproach\LargeEffect & \leftarrowapproach\LargeEffect & \leftarrowapproach\LargeEffect & \leftarrowapproach\LargeEffect & \leftarrowapproach\LargeEffect \\ 
& \fullWptSearch & \RandomSel & \rightarrowapproach\LargeEffect & \noDifference & \leftarrowapproach\LargeEffect & \leftarrowapproach\LargeEffect & \leftarrowapproach\LargeEffect & \leftarrowapproach\LargeEffect \\ 
& \fullWptSearch & \KmeansSel & \leftarrowapproach\LargeEffect & \leftarrowapproach\LargeEffect & \leftarrowapproach\LargeEffect & \leftarrowapproach\LargeEffect & \leftarrowapproach\LargeEffect & \leftarrowapproach\LargeEffect 
 \\
\midrule
\multirow{5}{4em}{\mariner}  & \fullWptSearch & \KneeSel & \rightarrowapproach\LargeEffect & \rightarrowapproach\LargeEffect & \rightarrowapproach\LargeEffect & \rightarrowapproach\LargeEffect & \leftarrowapproach\MediumEffect \\ 
& \fullWptSearch & \MaxInstabilitySel & \rightarrowapproach\LargeEffect & \rightarrowapproach\LargeEffect & \rightarrowapproach\LargeEffect & \rightarrowapproach\LargeEffect & \rightarrowapproach\LargeEffect \\ 
& \fullWptSearch & \MinDiffWP & \rightarrowapproach\LargeEffect & \leftarrowapproach\LargeEffect & \leftarrowapproach\LargeEffect & \leftarrowapproach\LargeEffect & \leftarrowapproach\LargeEffect \\ 
& \fullWptSearch & \RandomSel & \rightarrowapproach\LargeEffect & \leftarrowapproach\MediumEffect & \rightarrowapproach\MediumEffect & \noDifference & \leftarrowapproach\LargeEffect \\ 
& \fullWptSearch & \KmeansSel & \leftarrowapproach\LargeEffect & \leftarrowapproach\LargeEffect & \leftarrowapproach\LargeEffect & \leftarrowapproach\LargeEffect & \leftarrowapproach\LargeEffect 
 \\
\bottomrule
\end{tabular}
\end{table}
The analysis reveals several distinct trends in the performance.

Firstly, at the first waypoint (\waypointGenericIndex{2}), most variations of \approach, with the exception of \KmeansSel, maintain a median HV that is visually higher than that of \fullWptSearch. This observation is statistically confirmed in \Cref{tab:StatisticalTestsFull}, where \KneeSel, \MaxInstabilitySel, and \RandomSel show a statistically larger effect size compared to \fullWptSearch.

Secondly, for the vessels \resmus and \nspauv, a performance gap exists between \fullWptSearch and the statistically best-performing incremental variations, such as \KneeSel and \MaxInstabilitySel, though this gap narrows between the middle waypoints (\waypointGenericIndex{3} to \waypointGenericIndex{5}). For the \mariner vessel, \MaxInstabilitySel consistently maintains a higher median HV than \fullWptSearch through all waypoints.

Thirdly, as the search reaches the final waypoints (\waypointGenericIndex{6} to the last waypoint) for \resmus and \nspauv, the median HV for \fullWptSearch is higher than that of \approach variants. The statistical tests for the last waypoint, \waypointGenericIndex{7}, indicate that \fullWptSearch becomes significantly better than \approach at this stage. This is likely because the objective functions for \fullWptSearch are based on the entire \setWaypointsGeneric, whereas the incremental approach cannot adapt fixed prior waypoint values.

Lastly, in terms of overall consistency, \KmeansSel performs statistically worse than \fullWptSearch across all waypoints and vessels, typically with a large effect size. While statistically best variants such as \KneeSel and \MaxInstabilitySel show early superiority, the statistical advantages shift towards \fullWptSearch as the search progresses, particularly for the underwater vessels (i.e., \resmus and \nspauv). However, for the overwater vessel \mariner, \MaxInstabilitySel remains statistically superior to \fullWptSearch across the entire trajectory.

\subsubsection{Execution Time}
To evaluate the time efficiency of \fullWptSearch and \approach, we analyze the computational time required to process the full waypoint set and the latency incurred by detecting undesired navigation behaviors.

\begin{figure}[!t]
\centering
\begin{subfigure}[b]{0.45\linewidth}
\centering
\includegraphics[width=\textwidth]{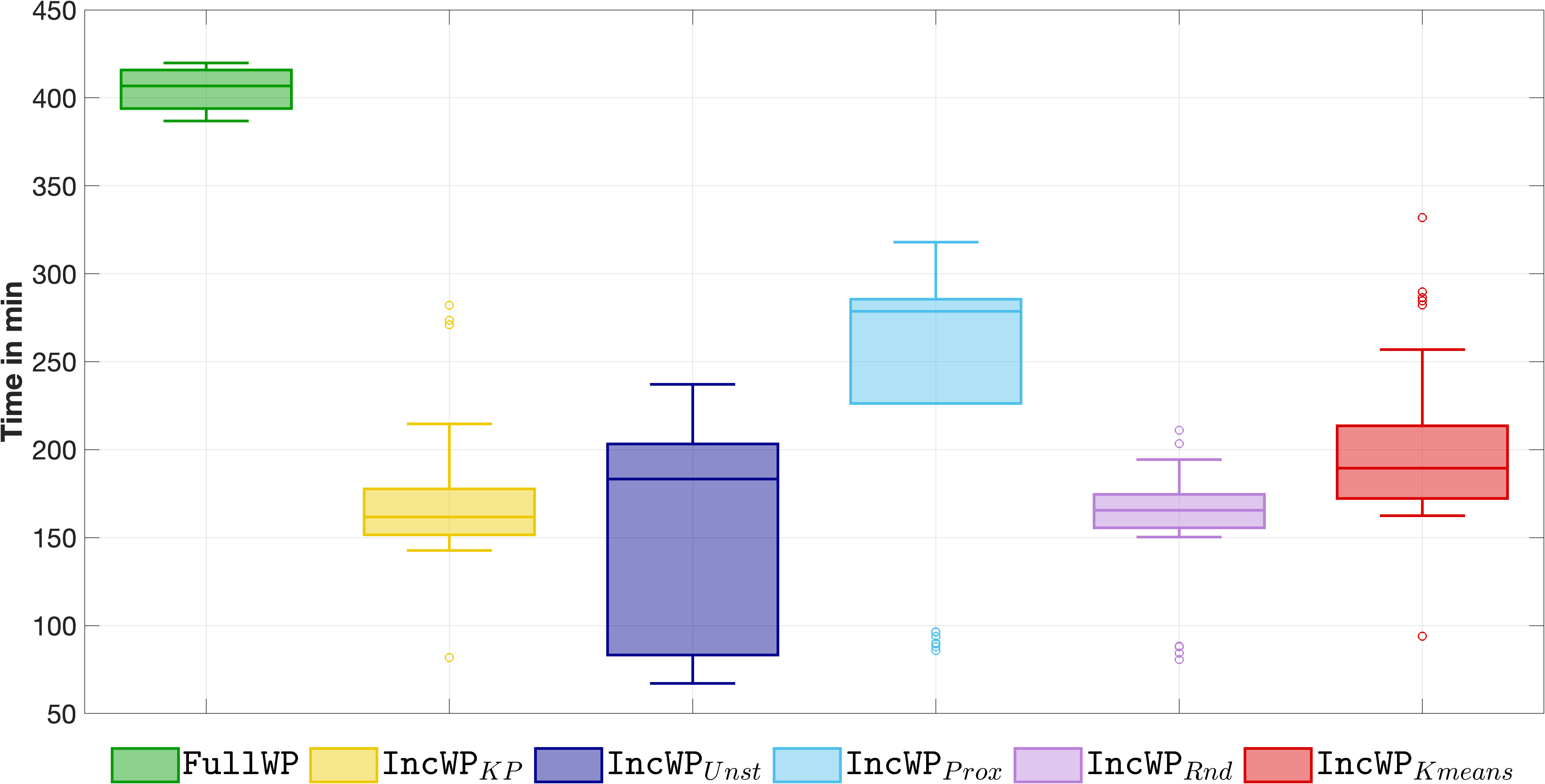}
\caption{\resmus: total computational time. }
\label{fig:TimeBoxplotALL_Remus}
\end{subfigure}
\begin{subfigure}[b]{0.45\linewidth}
\centering
\includegraphics[width=\textwidth]{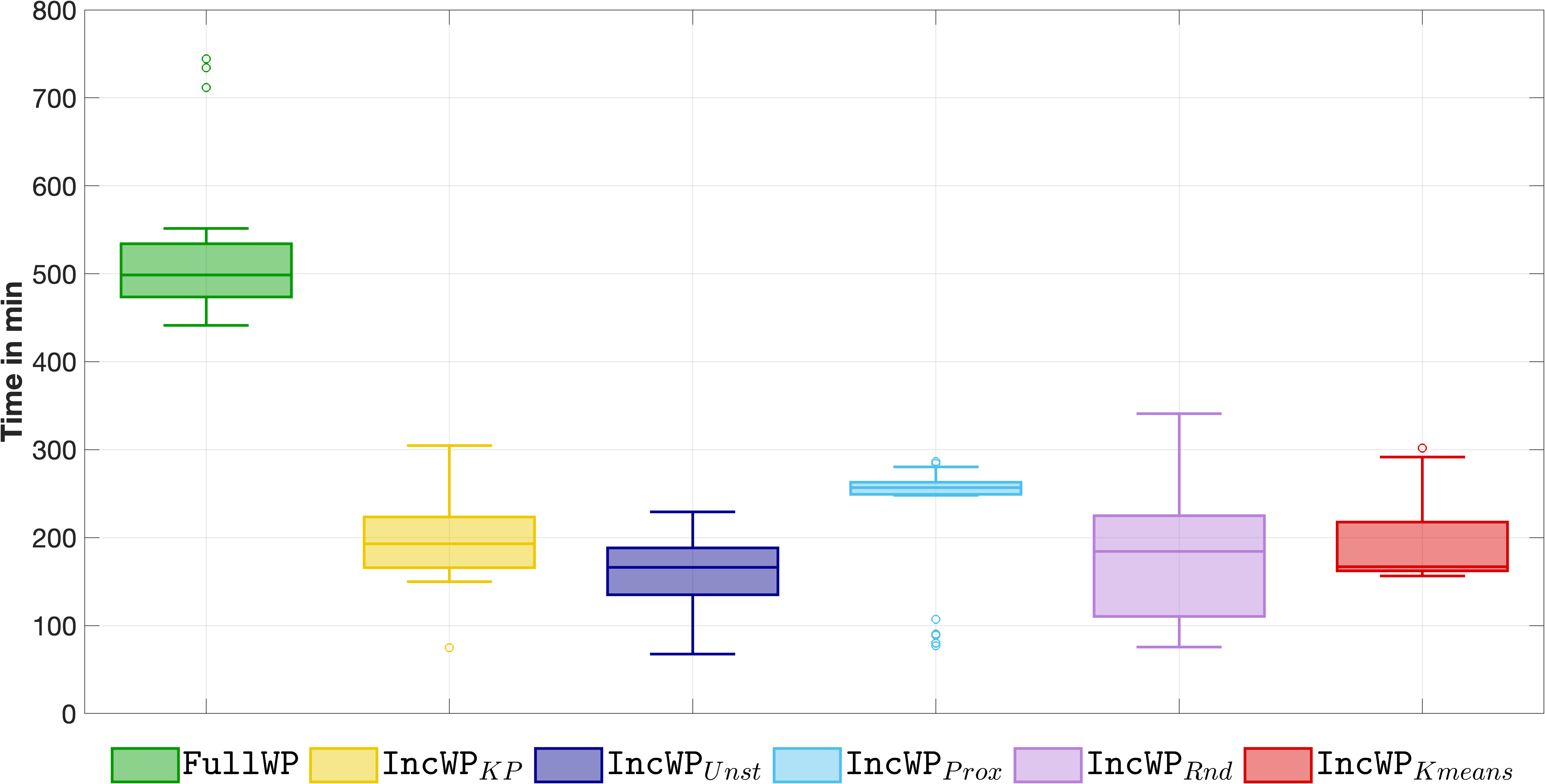}
\caption{\nspauv: total computational time.}
\label{fig:TimeBoxplotALL_Nspauv}
\end{subfigure}
\begin{subfigure}[b]{0.45\linewidth}
\centering
\includegraphics[width=\textwidth]{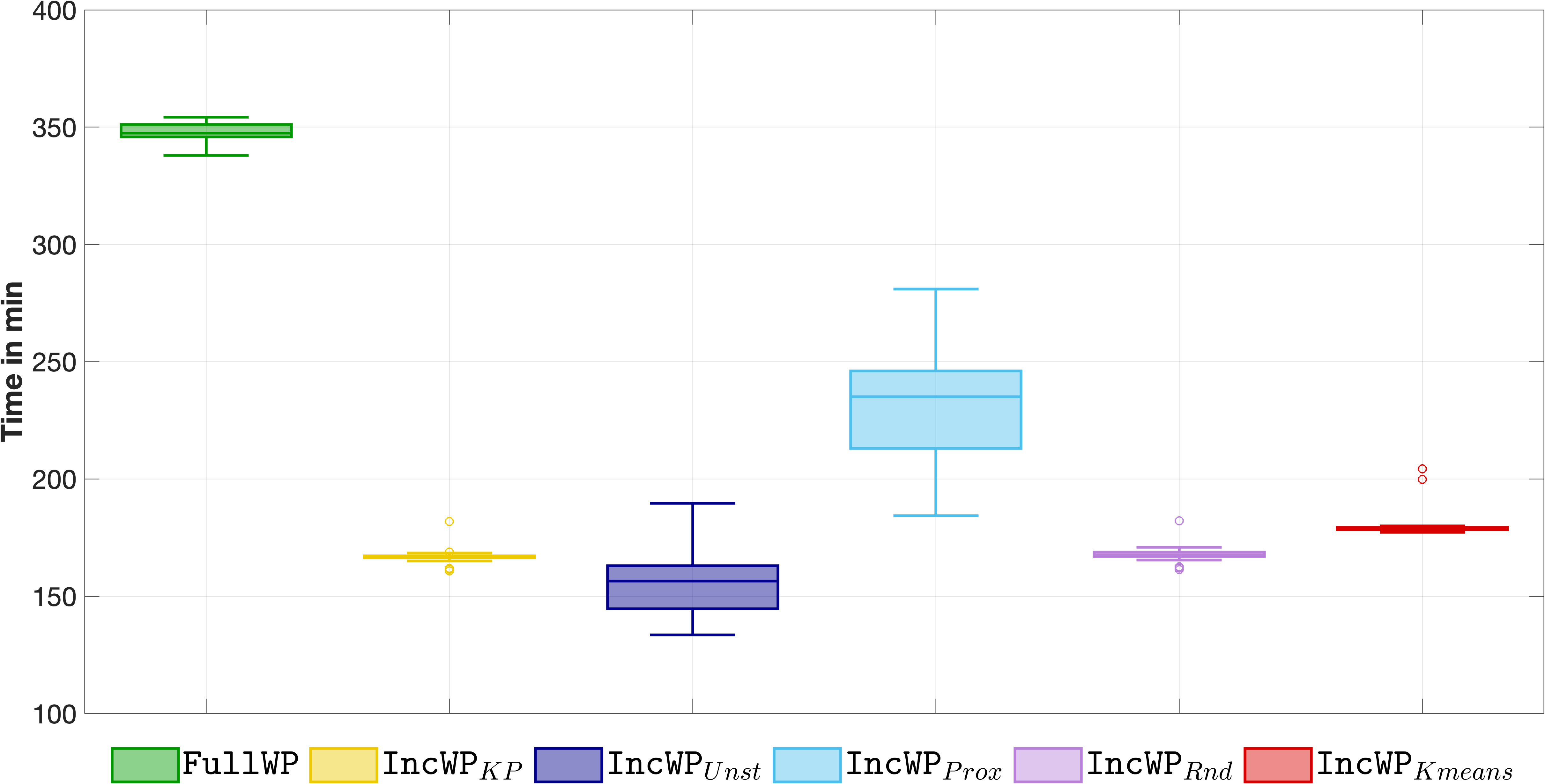}
\caption{\mariner: total computational time.}
\label{fig:TimeBoxplotALL_Mariner}
\end{subfigure}
\caption{RQ1, RQ2: Total computational time used by \fullWptSearch and \approach. Each subfigure represents the computational time for each case study across all experiments. The boxplots illustrate the median, interquartile range, and outliers across the experiments. From left to right, color coding identifies: \fullWptSearch (green), \KneeSel (yellow), \MaxInstabilitySel (dark blue),\MinDiffWP (light blue), \RandomSel (light purple), and \KneeSel (red).
}
\label{fig:TimeOverallBoxplot}
\end{figure}

\textbf{Computational time.}
Across all vessels, \fullWptSearch consistently requires the highest computational time. As shown in the total time boxplots in \Cref{fig:TimeOverallBoxplot}, for each vessel, \fullWptSearch median runtime is significantly higher than any incremental variant.
\begin{figure}[!t]
\centering
\begin{subfigure}[b]{\linewidth}
\includegraphics[width=\textwidth]{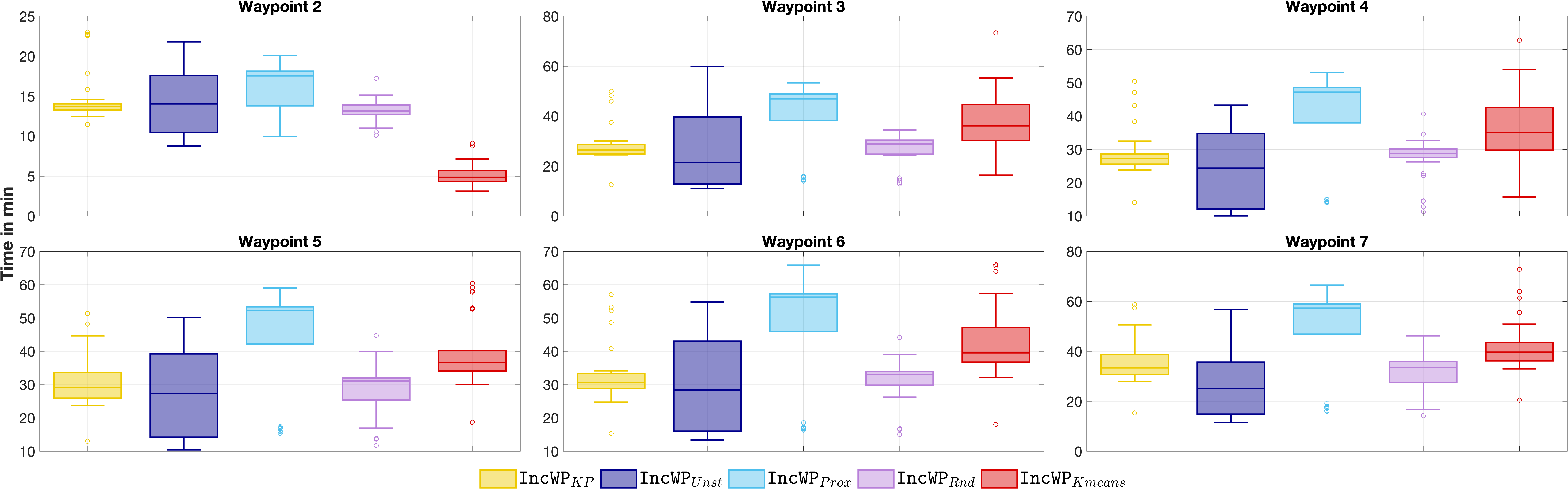}
\caption{\resmus: computational time for \waypointGenericIndex{2} to \waypointGenericIndex{7}.}
\label{fig:TimeBoxplotWP_Remus}
\end{subfigure}
\begin{subfigure}[b]{\linewidth}
\includegraphics[width=\textwidth]{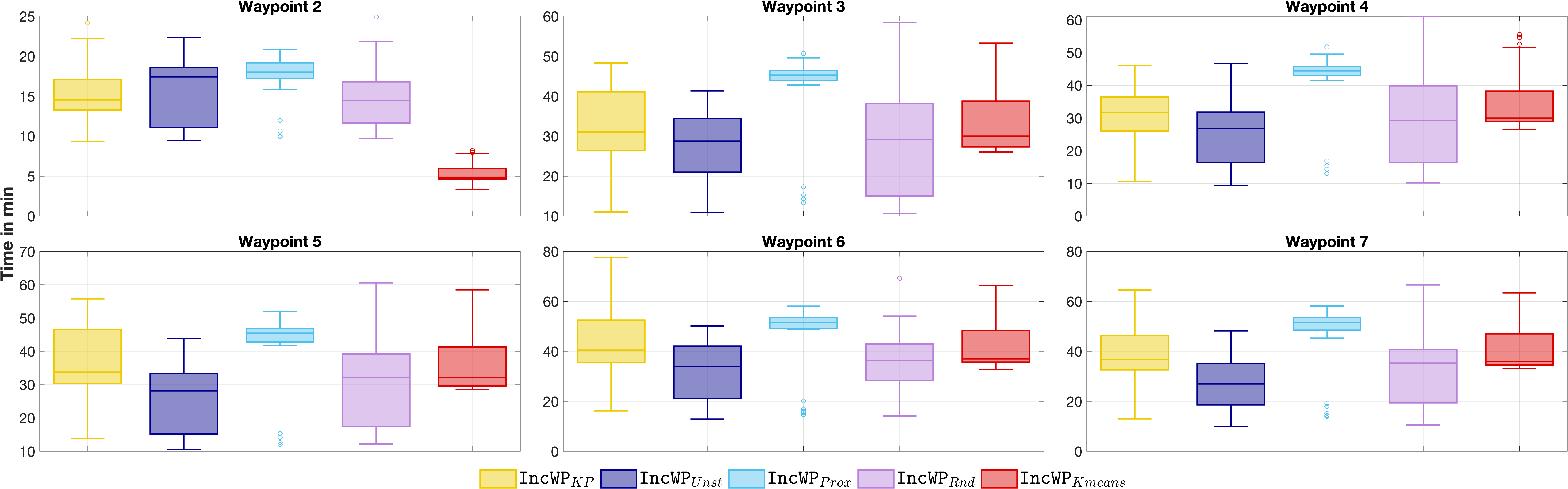}
\caption{\nspauv: computational time for \waypointGenericIndex{2} to \waypointGenericIndex{7}.}
\label{fig:TimeBoxplotWP_Nspauv}
\end{subfigure}
\begin{subfigure}[b]{\linewidth}
\includegraphics[width=\textwidth]{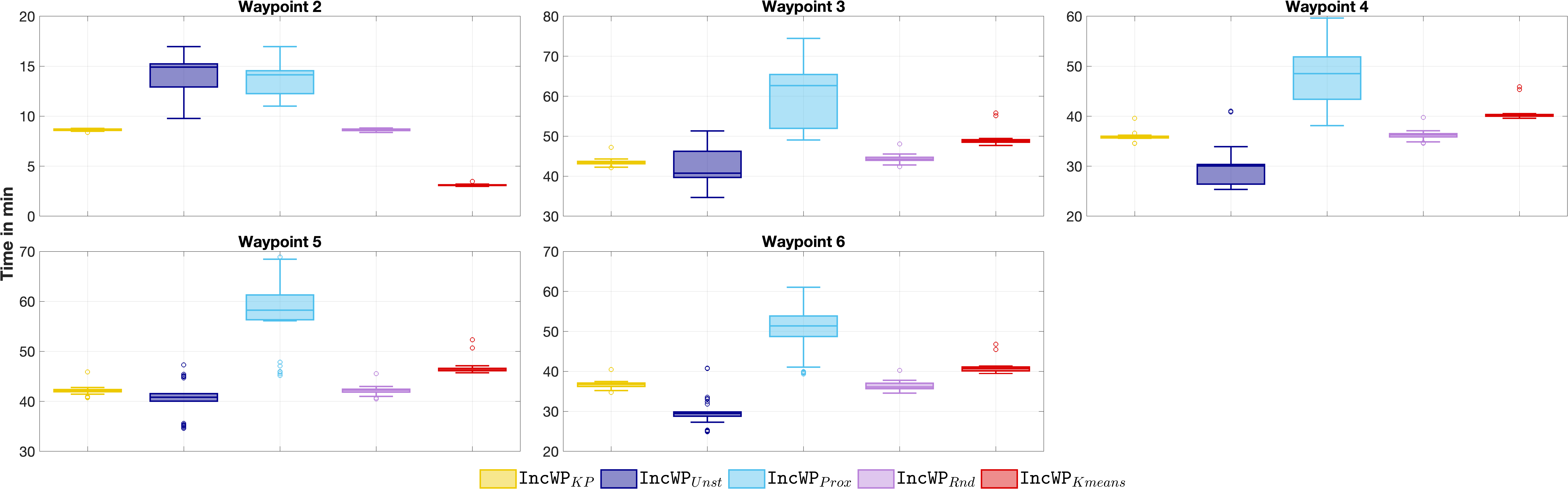}
\caption{\mariner: computational time for \waypointGenericIndex{2} to \waypointGenericIndex{6}.}
\label{fig:TimeBoxplotWP_Mariner}
\end{subfigure}
\caption{RQ1, RQ2: Total computational time used by \approach. Each subfigure represents the computational time for each case study. In each subfigure, each subplot represents the corresponding time for a specific \waypointGeneric. The boxplots illustrate the median, interquartile range, and outliers across the experiments. From left to right, color coding identifies: \KneeSel (yellow), \MaxInstabilitySel (dark blue),\MinDiffWP (light blue), \RandomSel (light purple), and \KneeSel (red).}
\label{fig:TimeBoxplot}
\end{figure}
Specifically, the minimum time for \fullWptSearch exceeds the maximum time of any incremental approach across all vessels.

All incremental variants substantially reduced the execution time compared to \fullWptSearch. \MaxInstabilitySel typically emerges as the most efficient, maintaining the lowest average total time across all vessels. While \fullWptSearch exhibits lower diversity in its runtime, indicating consistent execution times, \MaxInstabilitySel shows a wider distribution in the boxplots, reflecting higher variance between individual experiments. 

\begin{figure}[t]
\centering
\begin{subfigure}[b]{\textwidth}
\centering
\includegraphics[width=0.85\linewidth]{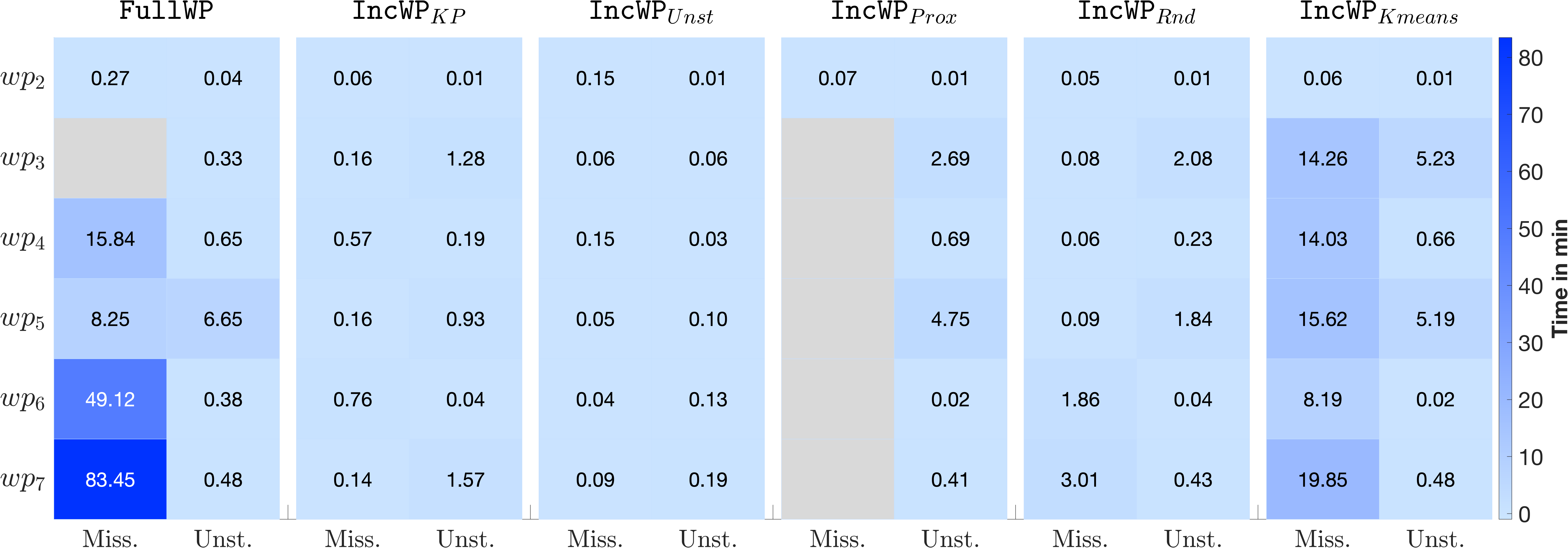}
\caption{\resmus: Detection latency for the waypoints raining from \waypointGenericIndex{2} to \waypointGenericIndex{7}.}
\label{fig:TimeToFirst_Remus}
\end{subfigure}
\hfill
\begin{subfigure}[b]{\textwidth}
\centering
\includegraphics[width=0.85\linewidth]{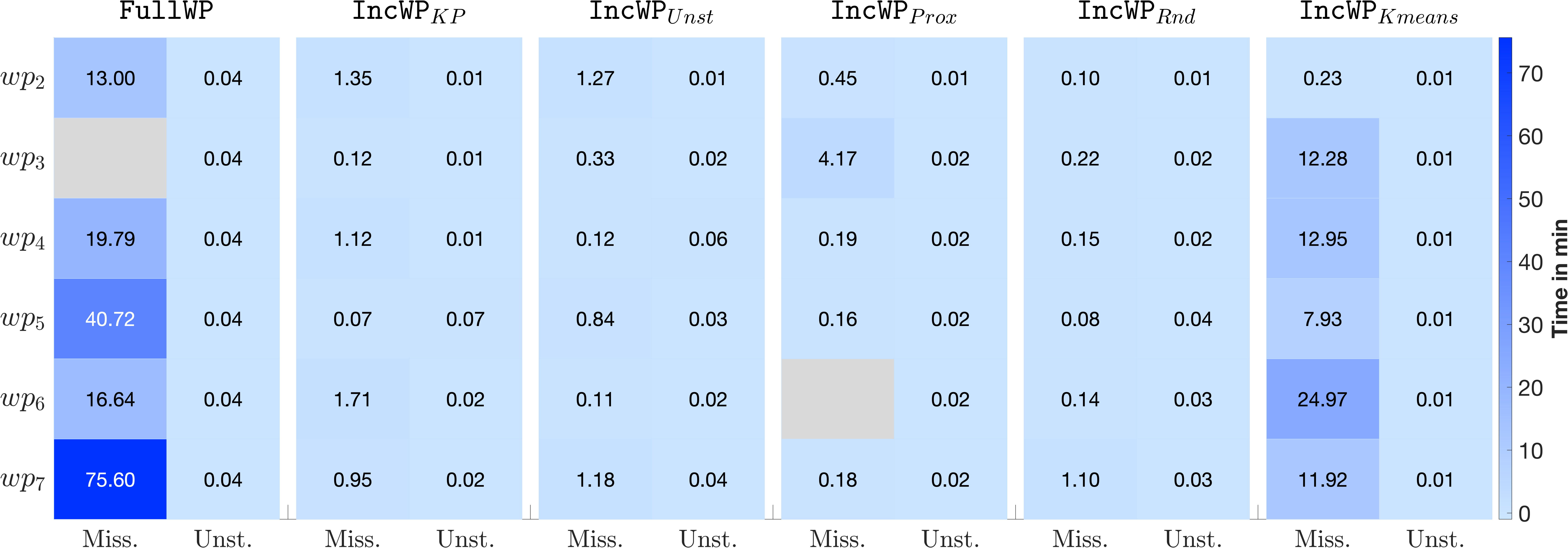}
\caption{\nspauv: Detection latency for the waypoints raining from \waypointGenericIndex{2} to \waypointGenericIndex{7}.}
\label{fig:TimeToFirst_Nspauv}
\end{subfigure}
\hfill
\begin{subfigure}[b]{\textwidth}
\centering
\includegraphics[width=0.85\linewidth]{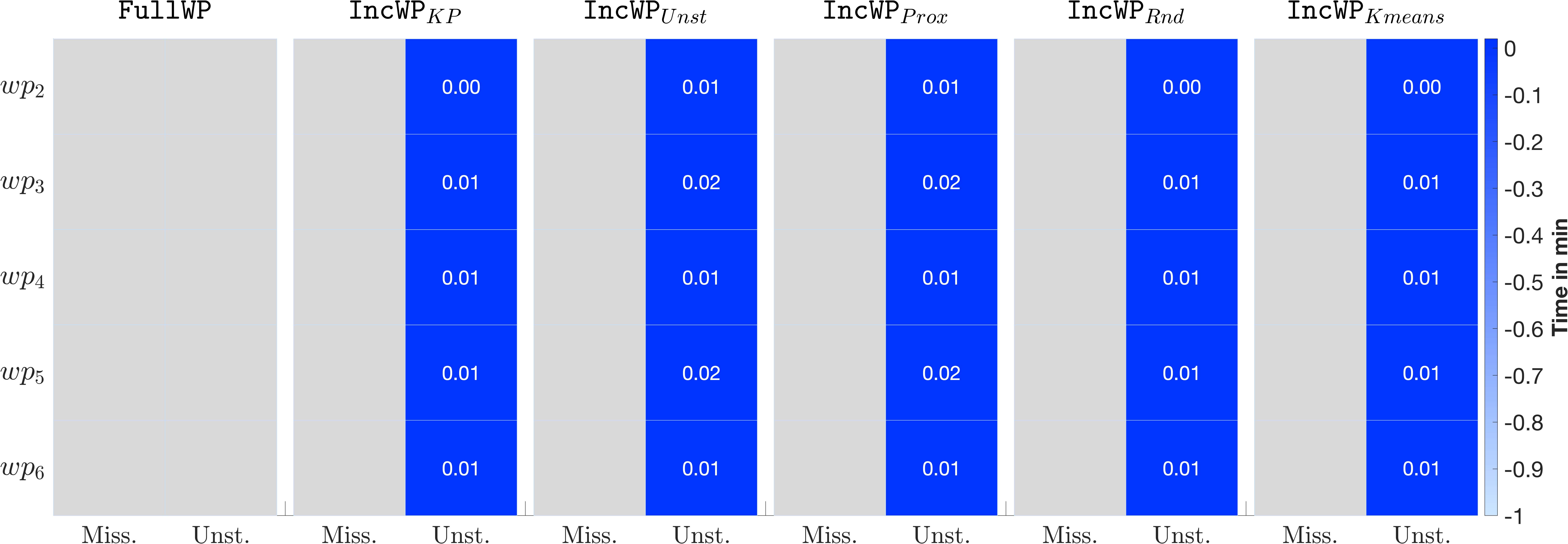}
\caption{\mariner: Detection latency for the waypoints raining from \waypointGenericIndex{2} to \waypointGenericIndex{6}.}
\label{fig:TimeToFirst_Mariner}
\end{subfigure}
\hfill
\caption{RQ1, RQ2: Heatmap presenting the average time to detect undesired behavior, i.e. \missingPath (Miss.) and \unstablepath (Unst.), for each \fullWptSearch and each variation of \approach and each waypoint in the set of waypoints. The time is presented in minutes. The intensity of blue indicates detection latency, ranging from light blue (short time) to dark blue (long time). If an undesired behavior is not detected, the corresponding cell is gray.}
\label{fig:TimeToFirst}
\end{figure}

\textbf{Average time for detection of undesired behavior.}
The detection latency heatmaps in \Cref{fig:TimeToFirst} show the average timestamp at which undesired behaviors, specifically \missingPath (Miss.) and \unstablepath (Unst.) paths, are first identified.
The heatmaps reveal that for \resmus and \nspauv, \approach identifies the instances of \missingPath paths significantly faster than the baseline. Specifically, excluding \KmeansSel, \approach variations generally detect the first \missingPath path faster. In contrast, \fullWptSearch is notably slower or fails entirely to detect certain behaviors in early stages. For instance, it detects no \missingPath paths for \waypointGenericIndex{3} for these vessels. For \nspauv, \fullWptSearch detected \unstablepath behavior in \num{0.04} minutes, while incremental approaches achieved slightly faster detections. Most significantly, \fullWptSearch failed to detect any \unstablepath or \missingPath behavior for the \mariner vessel, whereas the incremental variants successfully identified these failures across all waypoints.

A critical advantage of the incremental approach is the reduction in latency: \approach allows navigation planning to commence immediately after evaluating \waypointGenericIndex{2}, whereas \fullWptSearch requires the entire simulation to complete first.

The results demonstrate that \approach provides substantial computational saving and a faster time-to-detect for navigation failures compared to \fullWptSearch. By generating waypoints sequentially, the approach enables the identification of undesirable behaviors much earlier in the simulation, particularly for vessels where the baseline fails to uncover critical errors.

\subsubsection{Evaluation of path type distribution}

\begin{figure}[t]
\centering
\begin{subfigure}[b]{\textwidth}
\centering
\includegraphics[width=0.85\linewidth]{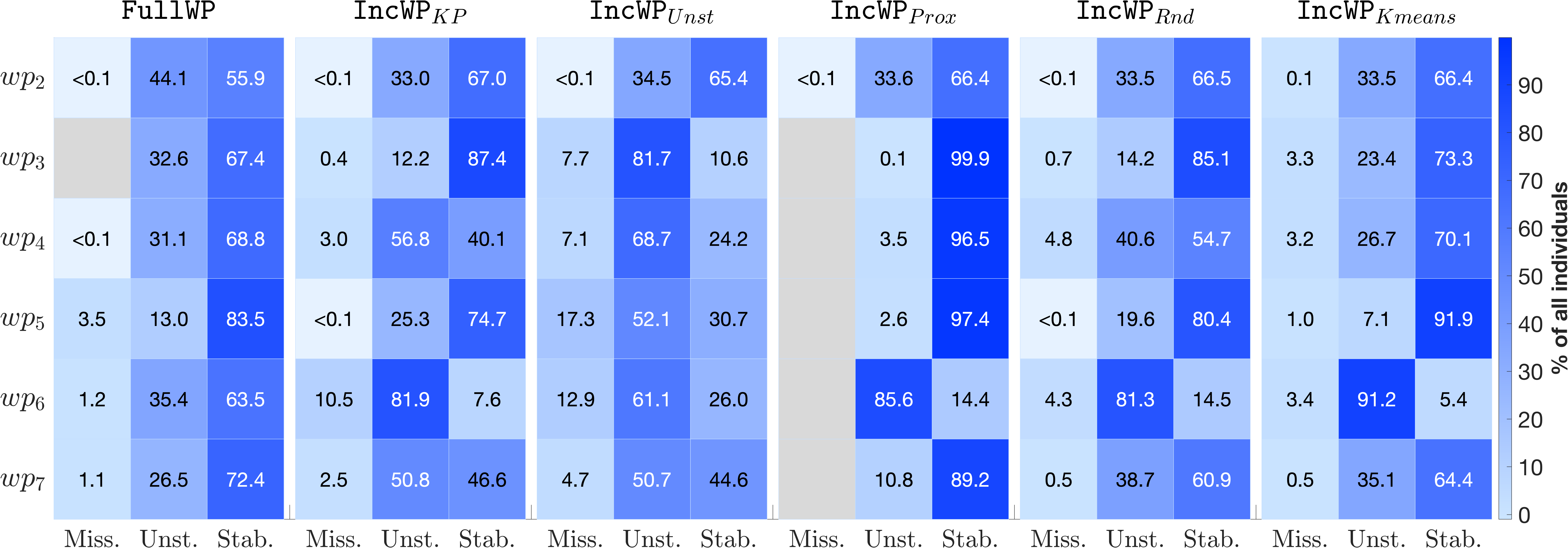}
\caption{Path type distribution for the vessel \resmus.}
\label{fig:Distance_Remus}
\end{subfigure}
\hfill
\begin{subfigure}[b]{\textwidth}
\centering
\includegraphics[width=0.85\linewidth]{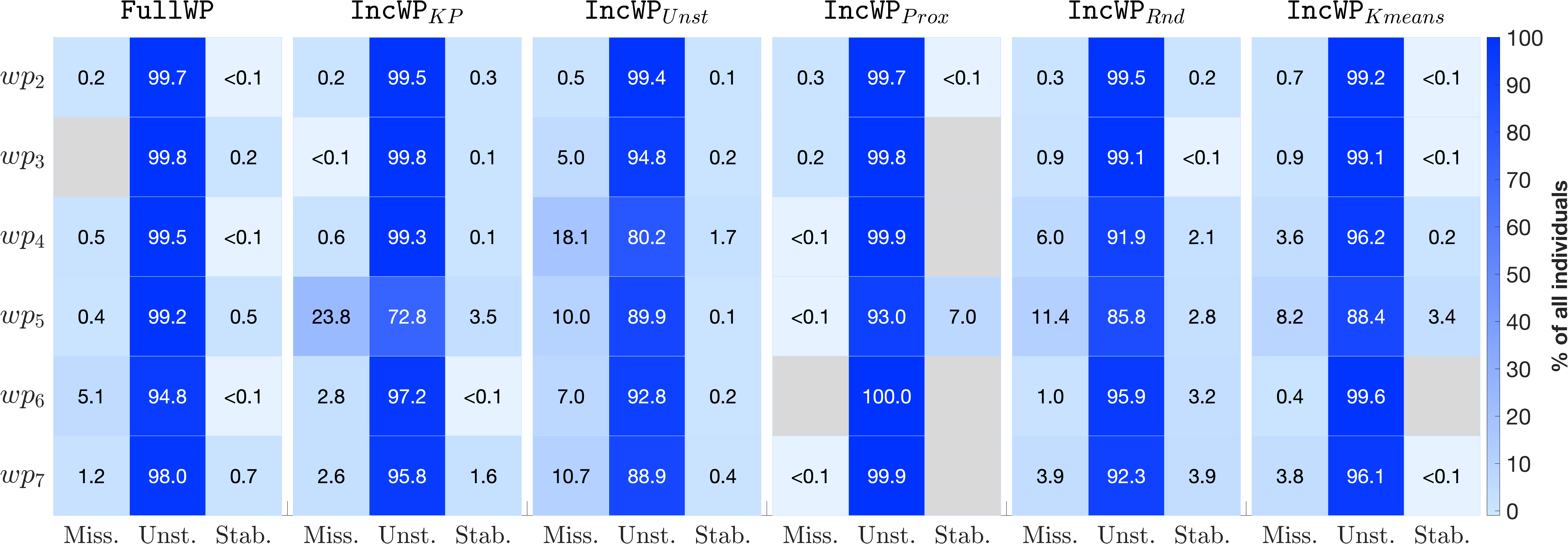}
\caption{Path type distribution for the vessel \nspauv.}
\label{fig:Distance_Nspauv}
\end{subfigure}
\begin{subfigure}[b]{\textwidth}
\centering
\includegraphics[width=0.85\linewidth]{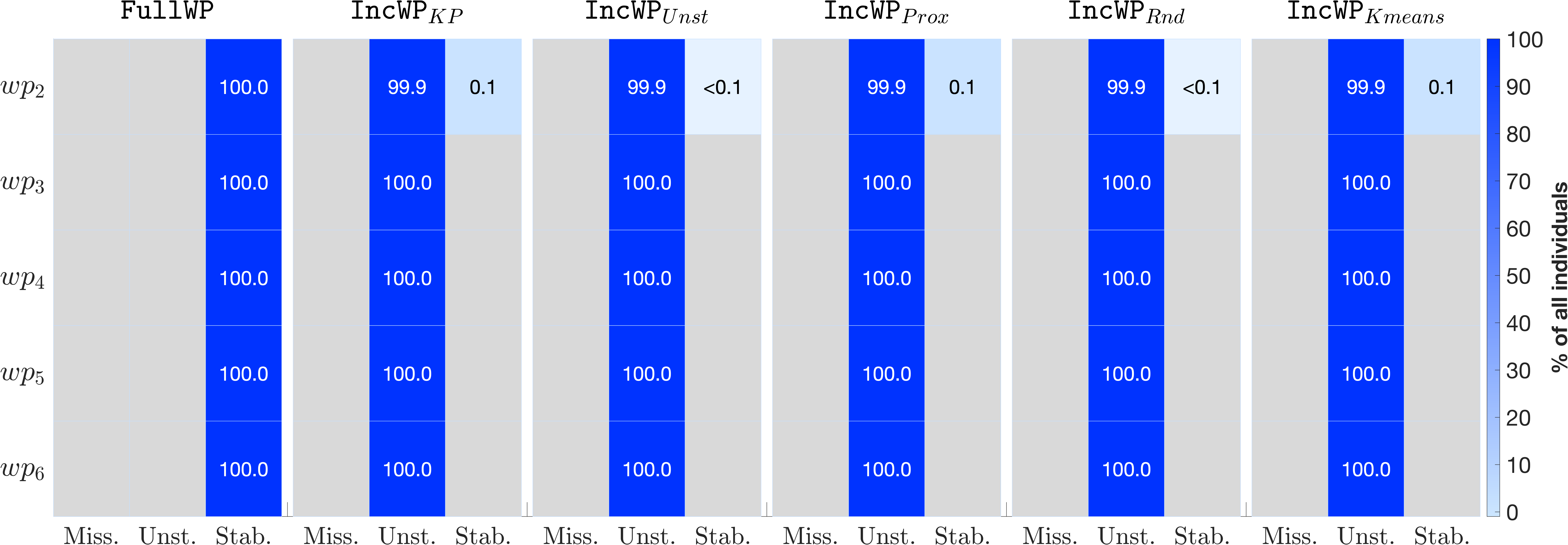}
\caption{Path type distribution for the vessel \mariner.}
\label{fig:Distance_Mariner}
\end{subfigure}
\hfill
\caption{RQ1, RQ2: Distribution of path behaviors for \fullWptSearch and the variations of \approach. The heatmap illustrates the percentage of paths categorized as \missingPath (Miss.), \unstablepath (Unst.), and \stablepath (Stab.) for each waypoint. Values marked as < 0.1 indicate less than 0.1\%. For each approach and waypoint, the percentages add up to 100\%. The intensity of the blue color corresponds to the percentage: light blue indicates a low percentage, and dark blue indicates a high percentage. A gray cell indicates that the corresponding approach did not detect any paths of that corresponding path type and waypoint.}
\label{fig:Distance}
\end{figure}

The final evaluation of this RQ examines the distribution of the detected path types, \stablepath, \unstablepath, and \missingPath. \Cref{fig:Distance} presents a heatmap of these distributions across all vessels, waypoints, and \fullWptSearch and \approach for each variation.
Each cell in the heatmap shows the percentage of all the generated individuals categorized into a specific behavior, with blue intensity corresponding to the percentage, and gray cells indicate that no instances of that type and waypoint were detected for the corresponding approach.

Regarding the general trends observed in these distributions, \fullWptSearch initially identifies a higher percentage of \unstablepath paths for the earlier waypoints compared to \approach. For example, at \waypointGenericIndex{2} for \resmus, \fullWptSearch detects a \num{44.1}\% of \unstablepath paths, while \approach variants detects approximately \num{33}\%. However, as the search progresses and the number of waypoints increases, a clear shift occurs, in which \approach detects more unstable paths than \fullWptSearch. This suggests that \approach becomes more effective at uncovering undesired behaviors in the later stages of the trajectory.

These results vary substantially by vessel type. For \mariner, \fullWptSearch is unable to detect any unstable or missing behaviors across the entire trajectory, yielding \num{100}\% \stablepath paths for every waypoint. Conversely, all variations of \approach successfully uncover navigation failures for this vessel. For \resmus and \nspauv, \fullWptSearch initially identifies \unstablepath behavior well but fails to detect any \missingPath for \waypointGenericIndex{3}. \approach variants demonstrate a superior ability to identify failures starting from \waypointGenericIndex{3}, with specific variations like \MaxInstabilitySel detecting a higher percentage of both \missingPath and \unstablepath paths. 

The distribution ratios are dependent on the selection strategy. For instance, \MinDiffWP and \KmeansSel often fail to detect missing paths for certain waypoints or show a much higher ratio of stable paths than the top-performing variants.

In summary, the distance-based analysis of path behaviors reveals that while \fullWptSearch is initially effective at detecting unstable behaviors at \waypointGenericIndex{2}, it fails to maintain this performance as the search complexity increases. Specifically for the \mariner vessel, \fullWptSearch fails to detect any navigation failures at any waypoint, whereas \approach variants successfully uncover both missing and unstable paths across the entire trajectory. The effectiveness of these distributions is highly sensitive to the selection strategy: top-performing variations, such as \MaxInstabilitySel, consistently push the population towards undesirable behaviors, whereas variations such as \MinDiffWP and \KmeansSel often yield a higher proportion of stable paths or fail to detect failures entirely.

\conclusion{\textbf{Conclusion for RQ1}: 
\approach is a highly efficient alternative to \fullWptSearch. While \fullWptSearch offers global flexibility, leading to a superior HV for \setWaypointsGeneric, it suffers from excessive computational time. Furthermore, \fullWptSearch demonstrates a critical inability to detect undesired behavior for \mariner. Conversely, \approach significantly reduced detection latency, allowing errors to be identified within minutes rather than hours. Provided a robust selection strategy is being used, \approach offers a more practical, adaptive, and time-effective framework. }

\subsection{RQ2: Comparative Analysis of Selection Strategies}
This research question evaluates the impact of different selection strategies on the performance and behavior of \approach. We analyze the results by comparing the five selection variants (\KneeSel, \MaxInstabilitySel, \MinDiffWP, \RandomSel, and \KmeansSel), using the metrics and statical analysis described in \Cref{subsec:RQ0metrics,subsec:RQ1metrics,subsec:RQ2metrics}. The results are presented ccvstarting with the statistical analysis of the HV, execution time, path type distribution, and finally the structural diversity and uniqueness of the generated paths.

\subsubsection{Statistical Analysis of Hypervolume}
The HV distribution for each variation across the three vessels is presented in the boxplots in \Cref{fig:HVremus,fig:HVnspauv,fig:HVmariner}, while the statistical analysis in \Cref{tab:StatisticalTestsApproaches}.
\begin{table}[t]
\centering
\caption{RQ2: Statistical comparison of hypervolume across vessels \resmus, \nspauv and \mariner. Each row compares each variation of \approach against the other variations, for each waypoint. Results are based on the Mann-Whitney U test for statistical significance and Varga Delaney \Atwelve for effect size. The arrow direction indicates which approach performed significantly better. The fill of the circle represents the effect size magnitude (e.g., \smallStrength, \mediumStrength, and \largeStrength), while \noDifference indicates no statistically significant difference was found.}
\label{tab:StatisticalTestsApproaches}
\footnotesize
\begin{tabular}{cllrrrrrr}
\toprule
\vessel & First Approach & Second Approach & \waypointGenericIndex{2} & \waypointGenericIndex{3} & \waypointGenericIndex{4} & \waypointGenericIndex{5} & \waypointGenericIndex{6} & \waypointGenericIndex{7}\\
\midrule 
\multirow{10}{4em}{\resmus}  & \KneeSel & \MaxInstabilitySel & \noDifference & \rightarrowapproach\MediumEffect & \rightarrowapproach\LargeEffect & \rightarrowapproach\SmallEffect & \rightarrowapproach\SmallEffect & \rightarrowapproach\LargeEffect \\ 
& \KneeSel & \MinDiffWP & \noDifference & \leftarrowapproach\LargeEffect & \leftarrowapproach\LargeEffect & \leftarrowapproach\LargeEffect & \leftarrowapproach\LargeEffect & \leftarrowapproach\LargeEffect \\ 
& \KneeSel & \RandomSel & \noDifference & \leftarrowapproach\LargeEffect & \leftarrowapproach\LargeEffect & \leftarrowapproach\LargeEffect & \leftarrowapproach\LargeEffect & \leftarrowapproach\LargeEffect \\ 
& \KneeSel & \KmeansSel & \leftarrowapproach\LargeEffect & \leftarrowapproach\LargeEffect & \leftarrowapproach\LargeEffect & \leftarrowapproach\LargeEffect & \leftarrowapproach\LargeEffect & \leftarrowapproach\LargeEffect \\ 
& \MaxInstabilitySel & \MinDiffWP & \noDifference & \leftarrowapproach\LargeEffect & \leftarrowapproach\LargeEffect & \leftarrowapproach\LargeEffect & \leftarrowapproach\LargeEffect & \leftarrowapproach\LargeEffect \\ 
& \MaxInstabilitySel & \RandomSel & \noDifference & \leftarrowapproach\LargeEffect & \leftarrowapproach\LargeEffect & \leftarrowapproach\LargeEffect & \leftarrowapproach\LargeEffect & \leftarrowapproach\LargeEffect \\ 
& \MaxInstabilitySel & \KmeansSel & \leftarrowapproach\LargeEffect & \leftarrowapproach\LargeEffect & \leftarrowapproach\LargeEffect & \leftarrowapproach\LargeEffect & \leftarrowapproach\LargeEffect & \leftarrowapproach\LargeEffect \\ 
& \MinDiffWP & \RandomSel & \noDifference & \rightarrowapproach\MediumEffect & \rightarrowapproach\LargeEffect & \rightarrowapproach\LargeEffect & \rightarrowapproach\LargeEffect & \rightarrowapproach\LargeEffect \\ 
& \MinDiffWP & \KmeansSel & \leftarrowapproach\LargeEffect & \leftarrowapproach\LargeEffect & \leftarrowapproach\LargeEffect & \leftarrowapproach\LargeEffect & \leftarrowapproach\LargeEffect & \leftarrowapproach\MediumEffect \\ 
& \RandomSel & \KmeansSel & \leftarrowapproach\LargeEffect & \leftarrowapproach\LargeEffect & \leftarrowapproach\LargeEffect & \leftarrowapproach\LargeEffect & \leftarrowapproach\LargeEffect & \leftarrowapproach\LargeEffect 
 \\
\midrule
\multirow{10}{4em}{\nspauv}  & \KneeSel & \MaxInstabilitySel & \noDifference & \rightarrowapproach\LargeEffect & \noDifference & \rightarrowapproach\MediumEffect & \rightarrowapproach\LargeEffect & \noDifference \\ 
& \KneeSel & \MinDiffWP & \rightarrowapproach\MediumEffect & \leftarrowapproach\LargeEffect & \leftarrowapproach\LargeEffect & \leftarrowapproach\LargeEffect & \leftarrowapproach\LargeEffect & \leftarrowapproach\LargeEffect \\ 
& \KneeSel & \RandomSel & \noDifference & \leftarrowapproach\MediumEffect & \leftarrowapproach\LargeEffect & \leftarrowapproach\LargeEffect & \leftarrowapproach\LargeEffect & \leftarrowapproach\LargeEffect \\ 
& \KneeSel & \KmeansSel & \leftarrowapproach\LargeEffect & \leftarrowapproach\LargeEffect & \leftarrowapproach\LargeEffect & \leftarrowapproach\LargeEffect & \leftarrowapproach\LargeEffect & \leftarrowapproach\LargeEffect \\ 
& \MaxInstabilitySel & \MinDiffWP & \noDifference & \leftarrowapproach\LargeEffect & \leftarrowapproach\LargeEffect & \leftarrowapproach\LargeEffect & \leftarrowapproach\LargeEffect & \leftarrowapproach\LargeEffect \\ 
& \MaxInstabilitySel & \RandomSel & \noDifference & \leftarrowapproach\LargeEffect & \leftarrowapproach\LargeEffect & \leftarrowapproach\LargeEffect & \leftarrowapproach\LargeEffect & \leftarrowapproach\LargeEffect \\ 
& \MaxInstabilitySel & \KmeansSel & \leftarrowapproach\LargeEffect & \leftarrowapproach\LargeEffect & \leftarrowapproach\LargeEffect & \leftarrowapproach\LargeEffect & \leftarrowapproach\LargeEffect & \leftarrowapproach\LargeEffect \\ 
& \MinDiffWP & \RandomSel & \noDifference & \rightarrowapproach\LargeEffect & \rightarrowapproach\LargeEffect & \rightarrowapproach\LargeEffect & \rightarrowapproach\LargeEffect & \rightarrowapproach\LargeEffect \\ 
& \MinDiffWP & \KmeansSel & \leftarrowapproach\LargeEffect & \leftarrowapproach\LargeEffect & \leftarrowapproach\LargeEffect & \leftarrowapproach\LargeEffect & \leftarrowapproach\LargeEffect & \leftarrowapproach\MediumEffect \\ 
& \RandomSel & \KmeansSel & \leftarrowapproach\LargeEffect & \leftarrowapproach\LargeEffect & \leftarrowapproach\LargeEffect & \leftarrowapproach\LargeEffect & \leftarrowapproach\LargeEffect & \leftarrowapproach\LargeEffect 
 \\
\midrule
\multirow{10}{4em}{\mariner}  & \KneeSel & \MaxInstabilitySel & \noDifference & \rightarrowapproach\LargeEffect & \noDifference & \rightarrowapproach\LargeEffect & \rightarrowapproach\LargeEffect \\ 
& \KneeSel & \MinDiffWP & \noDifference & \leftarrowapproach\LargeEffect & \leftarrowapproach\LargeEffect & \leftarrowapproach\LargeEffect & \leftarrowapproach\LargeEffect \\ 
& \KneeSel & \RandomSel & \noDifference & \leftarrowapproach\LargeEffect & \leftarrowapproach\LargeEffect & \leftarrowapproach\LargeEffect & \leftarrowapproach\LargeEffect \\ 
& \KneeSel & \KmeansSel & \leftarrowapproach\LargeEffect & \leftarrowapproach\LargeEffect & \leftarrowapproach\LargeEffect & \leftarrowapproach\LargeEffect & \leftarrowapproach\LargeEffect \\ 
& \MaxInstabilitySel & \MinDiffWP & \noDifference & \leftarrowapproach\LargeEffect & \leftarrowapproach\LargeEffect & \leftarrowapproach\LargeEffect & \leftarrowapproach\LargeEffect \\ 
& \MaxInstabilitySel & \RandomSel & \leftarrowapproach\MediumEffect & \leftarrowapproach\LargeEffect & \leftarrowapproach\LargeEffect & \leftarrowapproach\LargeEffect & \leftarrowapproach\LargeEffect \\ 
& \MaxInstabilitySel & \KmeansSel & \leftarrowapproach\LargeEffect & \leftarrowapproach\LargeEffect & \leftarrowapproach\LargeEffect & \leftarrowapproach\LargeEffect & \leftarrowapproach\LargeEffect \\ 
& \MinDiffWP & \RandomSel & \noDifference & \rightarrowapproach\LargeEffect & \rightarrowapproach\LargeEffect & \rightarrowapproach\LargeEffect & \rightarrowapproach\LargeEffect \\ 
& \MinDiffWP & \KmeansSel & \leftarrowapproach\LargeEffect & \leftarrowapproach\LargeEffect & \leftarrowapproach\LargeEffect & \leftarrowapproach\LargeEffect & \leftarrowapproach\LargeEffect \\ 
& \RandomSel & \KmeansSel & \leftarrowapproach\LargeEffect & \leftarrowapproach\LargeEffect & \leftarrowapproach\LargeEffect & \leftarrowapproach\LargeEffect & \leftarrowapproach\LargeEffect 
 \\
\bottomrule
\end{tabular}
\end{table}
The results demonstrate that the selection strategy significantly affects the performance of \approach variation, with this effect consistent across all vessels.

First, \MaxInstabilitySel and \KneeSel consistently perform best across all vessels. As shown in the boxplots, these variants maintain a higher median HV throughout the waypoints. The statistical tests confirm this superiority for \resmus and \nspauv: \MaxInstabilitySel typically performs statistically better than all other variants, with medium-to-large effect sizes. In the case of \mariner vessel, both \MaxInstabilitySel and \KneeSel show a clear advantage, frequently resulting in a large effect size compared to the baselines (RQ0 and RQ1) and other approaches. 

Secondly, while \RandomSel performs better than \MinDiffWP, it does not reliably match the robustness of the top-performing approach variations. The boxplots show that the random selection strategy yields greater variance in performance.

Thirdly, \KmeansSel performs significantly worse than all other variations across every waypoint and vessel. The statistical tests indicate that this variation performs worse than the others. From the previous RQs, the results showed that this variation performed poorer than the two baselines.

\subsubsection{Execution Time}
The overall search time reflects the total duration used to complete the search across all waypoints. In the context of this RQ, this metric also evaluates the progression of time used from waypoint to waypoint, identifying whether certain selection strategies handle increasing trajectory completeness more efficiently than others. 

\textbf{Computational time.} 
Regarding the results, \MaxInstabilitySel typically performs best across all vessels. As illustrated in the boxplots in \Cref{fig:TimeBoxplot}, this variant shows the lowest median total time used, often outperforming \MinDiffWP and \KmeansSel by a significant margin. While \MaxInstabilitySel is the fastest on average, it also exhibits a larger spread in the boxplots, indicating that its efficiency is more sensitive to the specific search trajectories. In contrast, \RandomSel exhibits a more compressed time distribution, suggesting a more consistent time usage across experiments, although slightly slower than the top-performing variant.

\textbf{Average time for detection of undesired behavior.}
To analyze the average time to detect the first undesired behavior, we examine whether the selection strategy has a direct effect on the time required to detect navigation failures. As shown in the detection heatmaps in \Cref{fig:TimeToFirst}, there is a clear performance disparity between each variant, showing that simply being incremental is not enough: the choice of which solution to evolve is critical for rapid discovery. 

\MaxInstabilitySel and \KneeSel consistently achieve the lowest detection regardless of the vessel or waypoint. These strategies successfully leverage previously identified instability to uncover new failures immediately after a new waypoint is added. This suggests that prioritizing extreme instability or Pareto-optimal ``knee'' effectively steers the search towards the undesirable behavior much faster than other selection methods. In contrast, the random selection variant \RandomSel offers less predictable detection times. While it successfully finds failures, its performance at later waypoints occasionally lags behind the robust variants, indicating that random sampling lacks the direct pressure needed to consistently maintain the fastest discovery speed.

The choice of the strategy most significantly affects detection speed in the cases of \MinDiffWP and \KmeansSel. \MinDiffWP is biased towards the original stable waypoint, which inherently delays the discovery of \missingPath and \unstablepath paths across the trajectory. \KmeansSel suffers from a different issue; by splitting the evaluation budget across several clusters without regard for their stability, it fails to provide enough concentrated evaluation pressure to uncover failures as quickly as its counterparts. For the \mariner vessel, this gap is particularly noticeable. While \MaxInstabilitySel achieves rapid detection from the very first waypoint, \MinDiffWP and \KmeansSel exhibit a clear trend of higher latency across the entire set of waypoints.

\subsubsection{Evaluation of path type distribution}
This analysis evaluates how the different selection strategies influence the distribution of the various path behaviors. The distribution of the \stablepath, \unstablepath, and \missingPath paths is shown in the heatmap in \Cref{fig:Distance}, which shows the composition of the generated individuals at each waypoint for each vessel. 

For the overwater vessel \mariner, there are no significant differences among variations, other than \MaxInstabilitySel and \RandomSel that detect less than \num{0.1}\% of the population as \stablepath paths, while the others are at around \num{0.1}\% of \stablepath paths for the first waypoint \waypointGenericIndex{2}.

For the underwater vessels \resmus and \nspauv, the differences between the variations are more pronounced. Firstly, \MinDiffWP stands out from the rest where it detects more of one path type than the other variants. Specially for \resmus, \MinDiffWP for the majority detects \unstablepath and \stablepath paths, while for \nspauv \MinDiffWP detects for the majority \unstablepath and some \missingPath paths. For \resmus, \MinDiffWP fails to detect any \missingPath from the third waypoint and onward. For \nspauv the results are different: this approach detects fewer \stablepath compared to the other approaches, and mainly detects \unstablepath paths.

Secondly, across these two vessels, \MaxInstabilitySel stands out as the approach that detects a higher number of \missingPath and \unstablepath paths compared to the other approaches.

Thirdly, \KneeSel and \RandomSel have comparable performance. For the first half of the waypoints (i.e., \waypointGenericIndex{2}-\waypointGenericIndex{4}), \RandomSel detects a bit more undesired behavior compared to \KneeSel; however, for the later half of the waypoints (i.e., \waypointGenericIndex{5}-\waypointGenericIndex{7}), it is the opposite. 

Lastly, \KmeansSel detects a higher population of \stablepath for \nspauv across all waypoints. This is similar to \resmus, except for \waypointGenericIndex{6}, where it has the lowest \stablepath of all the generated solutions among the variations.

\subsubsection{Spatial Diversity of waypoints points}
\begin{figure}[t]
\centering
\begin{subfigure}[t]{\linewidth}
\centering
\includegraphics[width=0.9\linewidth]{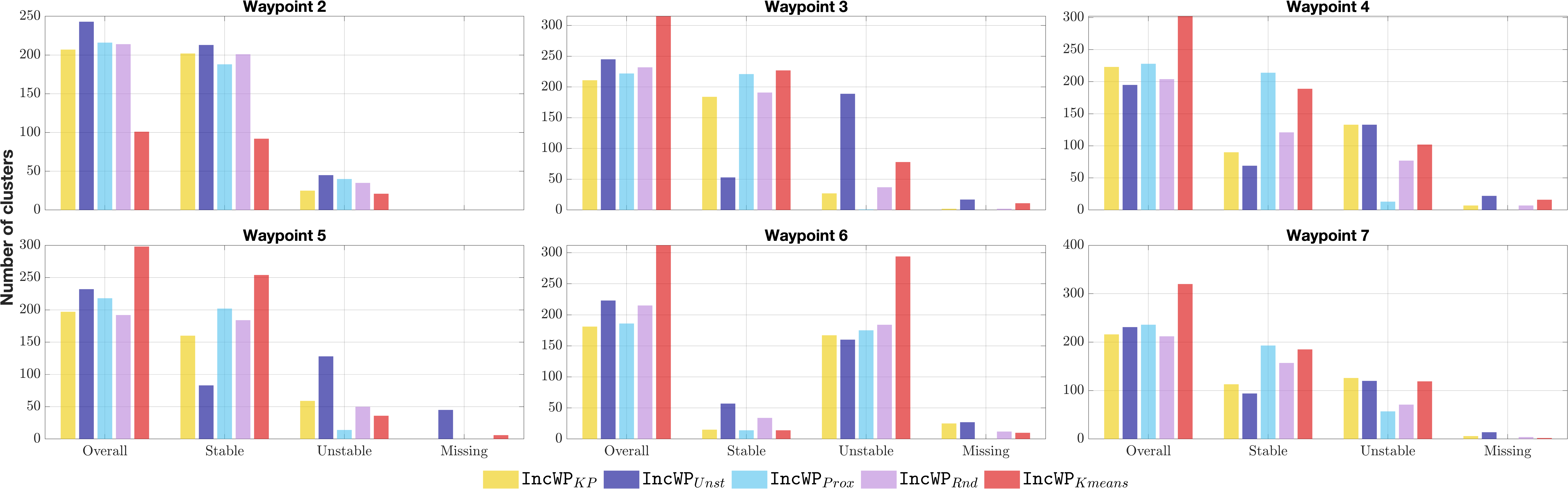}
\caption{\resmus: cluster count for \waypointGenericIndex{2} to \waypointGenericIndex{7}.}
\label{fig:clustersRemus}
\end{subfigure}
\begin{subfigure}[t]{\linewidth}
\centering
\includegraphics[width=0.9\linewidth]{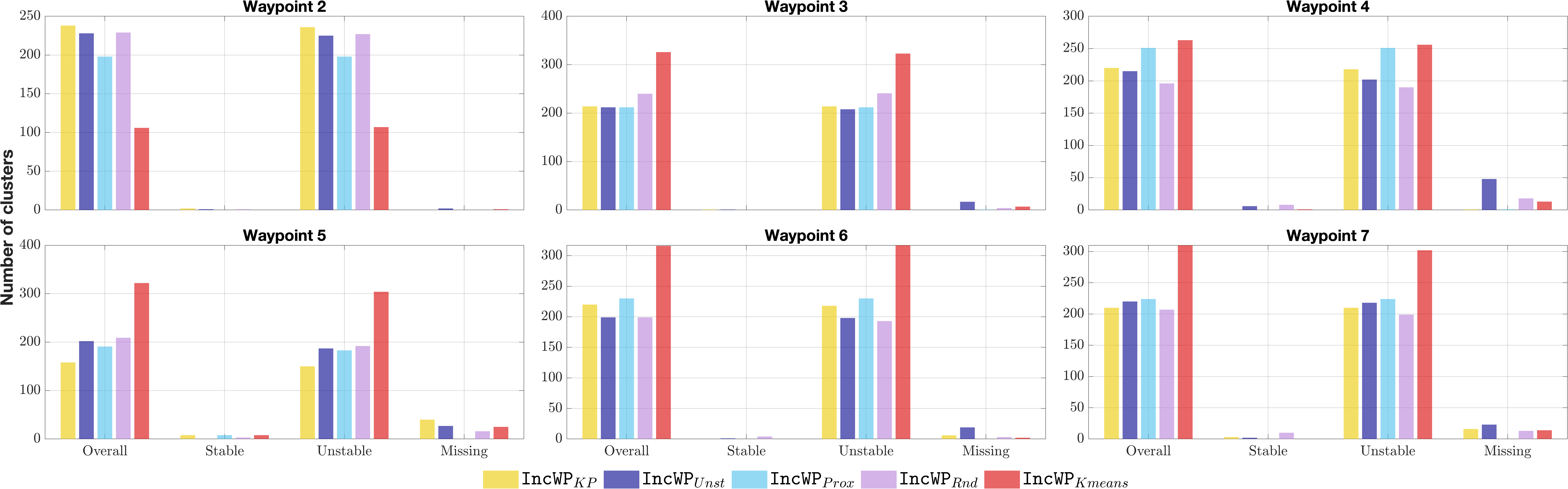}
\caption{\nspauv: cluster count for \waypointGenericIndex{2} to \waypointGenericIndex{7}.}
\label{fig:clustersNspauv}
\end{subfigure}
\begin{subfigure}[t]{\linewidth}
\centering
\includegraphics[width=0.9\linewidth]{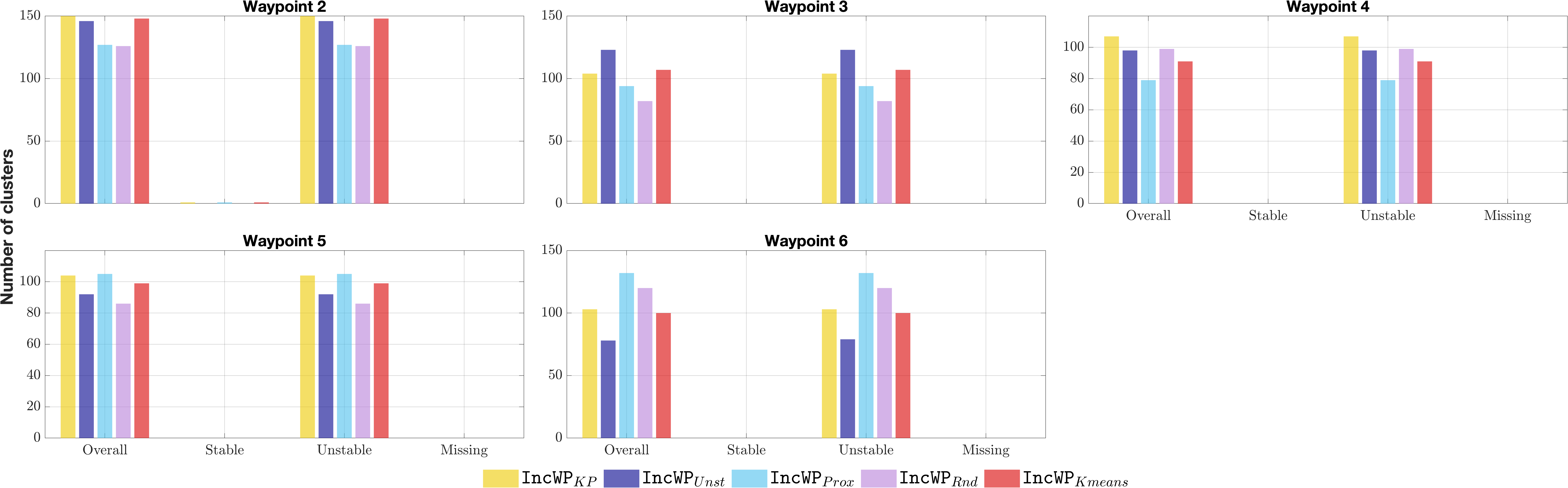}
\caption{\mariner: cluster count for \waypointGenericIndex{2} to \waypointGenericIndex{6}.}
\label{fig:clustersMariner}
\end{subfigure}
\caption{RQ2: Distribution of the number of clusters for each variation of \approach. Each subfigure represent the cluster count for each case study. In each subfigure, each subplot represents the corresponding cluster count for a specifc \waypointGeneric. The barplots provides the count of each variation of the approach group into four categories, based on the all individuals (overall) and the three path types (\stablepath, \unstablepath, \missingPath). From left to right, color coding identifies: \KneeSel (yellow), \MaxInstabilitySel (dark blue),\MinDiffWP (light blue), \RandomSel (light purple), and \KneeSel (red).}
\label{fig:clusters}
\end{figure}

The clustering analysis provides a spatial visualization of how each selection strategy explores the search space by observing the spread and density of generated solutions. This analysis utilizes \Cref{fig:clustersRemus,fig:clustersNspauv,fig:clustersMariner} to present the number of clusters identified for each path type across the vessels \resmus, \nspauv, and \mariner, respectively.
A higher cluster count serves as a direct indicator of greater spatial diversity discovered by the search for each waypoint. 
For the first waypoint, \waypointGenericIndex{2}, no selection method has been applied yet; therefore, there is no inherent difference between the approaches at this stage, except for \KmeansSel, which operates under a different search budget. For \resmus and \nspauv, there is no significant difference between the strategies, except for \KmeansSel, which generally yields fewer clusters, possibly due to the reduced budget allocation. 

As the number of waypoints increases, distinct trends emerge in how the different selection strategies manage the exploration. When considering the entire population without path categorization, \KmeansSel often yields more clusters than other variants for the vessel \resmus. This indicates that its multi-point selection strategy effectively spreads the search space across more distinct regions of the parameter space. Regarding path type diversity, both \MaxInstabilitySel and \KmeansSel yielded the highest cluster counts for \unstablepath and \missingPath path types. Specifically for the vessel \nspauv, \KmeansSel achieves the highest number of clusters for \missingPath paths. Since the evolution process remains the same across approaches, these variations demonstrate that the selection of the previous starting waypoints is a primary factor in determining the diversity of all generated individuals.

However, the high diversity of \KmeansSel comes at a notable trade-off, as it performs poorly on most other metrics, such as total time and hypervolume. This is likely because the search budget for each individual cluster is insufficient to achieve optimal performance. In contrast, \MaxInstabilitySel remains the most effective choice, balancing top performance in hypervolume and time usage with strong diversity across path types. These findings confirm that while adding more starting waypoints via clustering can increase spatial diversity, it does not necessarily yield a significant benefit relative to more targeted selection strategies such as \MaxInstabilitySel.

\conclusion{\textbf{Conclusion for RQ2}: 
The choice of selection strategy significantly dictates the effectiveness, efficiency, and spatial diversity of the incremental search. Empirical results demonstrate that \MaxInstabilitySel and \KneeSel are the most effective variants in terms of hypervolume coverage. \MaxInstabilitySel exhibits superior efficiency by yielding the shortest latency in detecting navigation failures, whereas \KneeSel effectively optimizes solution quality while preserving structural proximity to \setWaypointsOrig. Conversely, \MinDiffWP underperforms across primary metrics but remains highly viable if minimizing geometric deviation from the original trajectory is the primary constraint. Finally, \KmeansSel and \RandomSel fail to provide robust guidance due to evaluation budget fragmentation and a lack of targeted optimization pressure, respectively.}

\section{Discussion} \label{sec:discussion}

\subsection{Interpretation of findings}
The experimental results highlight a fundamental trade-off between the exhaustive nature of global search of \fullWptSearch and the focused efficiency of the incremental search approaches (i.e., \RandomSearch and each variation of \approach). By reducing the active search space to a single waypoint at a time, \approach enables more concentrated exploration of the local parameter space. This shift in focus explains why incremental variations, particularly \MaxInstabilitySel and \KneeSel, frequently outperformed the \fullWptSearch baseline in uncovering potential undesired behavior in the \mariner vessel, a case in which \fullWptSearch failed to detect any undesired behavior. We can sort the interpretation of the findings into two components, the first one addressing the comparison with the baselines (RQ0 and RQ1) and the comparison of the different selection strategies (RQ2).

\subsubsection{Comparison with Baselines}
The evaluation against the random incremental approach, \RandomSearch, validates the necessity of a guided evolutionary strategy for the complex maritime trajectory testing. While a simple random approach is sufficient for isolated waypoints, like \waypointGenericIndex{2} due to its low variance and competitive coverage, its effectiveness diminishes as the number of waypoints, and therefore complexity, increases. The strength of the \RandomSearch baseline lies in its simplicity for a single waypoint, and the random generation of waypoints intuitively generates a larger diversity of waypoints. On the other hand, the primary weakness is the random, unguided selection strategy, which hinders the baseline from selecting an appropriate starting waypoint and handling the increasing complexity of the problem.

The evaluation against the global set of waypoint search, \fullWptSearch, reveals that, while this approach offers high global flexibility, which occasionally yields superior HV for the full set of waypoints, it suffers from significant practical drawbacks. Its primary weaknesses are high computational cost and high detection latency, often requiring more than double the time of incremental variants. Furthermore, \approach demonstrates that by focusing the search budget on one waypoint at a time, it can uncover a higher percentage of failures while simultaneously reducing detection latency from hours to minutes.

Finally, the consistency in execution time observed across sequential waypoints confirms that \approach successfully manages the computational complexity of the problem. By fixing the previous waypoints and evolving only the current waypoint, the search avoids the exponential growth in execution time and complexity typically associated with increasing the number of waypoints. 

\subsubsection{Impact of Selection Strategies}
The divergence in performance among the \approach variations reveals that the logic used to select starting waypoints is important for the search quality. \MaxInstabilitySel and \KneeSel achieved high HV and the lowest detection accuracy by maintaining a strong guidance toward undesired behavior. This guidance effectively steers the search much faster than searches that prioritize individuals closest to \setWaypointsOrig, such as \MinDiffWP, which inherently delays the discovery of navigation errors. Based on the results, the interpretation is that while \RandomSel is a better alternative to \MinDiffWP, it suffers from a lack of guidance. Because it selects starting points for the next waypoint search from the Pareto front, it does not consistently prioritize the approach's aim. This leads to a wider spread in performance.

The poor performance of \KmeansSel provides a critical lesson in search budget management. Although the clustering strategy was intended to promote spatial diversity and succeeded in increasing the number of clusters for some path types, it suffered from budget fragmentation. By splitting the fixed evaluation budget across multiple cluster centers, the evolutionary process for each individual starting point lacked the necessary generations to reach high-quality failure regions.

\subsection{Practical and Research Implications}\label{subsec:researcptactucal}
The findings of this study offer several implications for the methodologies used to test maritime autonomous systems. By moving from a global search to an incremental search of each waypoint, we address the high computational cost and detection latency typically associated with maritime simulation-based testing. The implications can also be extended to other domains with high simulation costs.

\subsubsection{Practical Implications for Maritime Testing}
From a practical standpoint, \approach provides a more agile framework for navigating vulnerabilities. The approach's ability to detect undesirable behavior within minutes rather than hours is a critical advantage for iterative software development. This reduction in detection accuracy allows navigation planning and testing to commence immediately after evaluating the first few waypoints, rather than waiting for the entire simulation to complete.

Furthermore, the study demonstrates that the choice of selection strategy is a vital practical consideration. For practitioners prioritizing the rapid discovery of failure (i.e., \missingPath and \unstablepath paths), \MaxInstabilitySel and \KneeSel offer the most effective guidance. However, for scenarios where the vessel must remain as close as possible to the original set of waypoints, \MinDiffWP provides a viable, though slower, alternative. The flexibility to choose a selection method based on specific testing goals, whether speed, diversity, or proximity to the original waypoints, makes this approach highly adaptable to different industrial requirements. 

\subsubsection{Research Implications for Evolutionary Search}
For the research community, this research highlights the effectiveness of managing search complexity through problem decomposition. By treating each waypoint as an independent search variable while fixing the prior waypoints, we avoid exponential growth in complexity and simulation time. This sequential evaluation mimics the actual behavior of waypoint-based navigation software, which follows one coordinate point after another. 

The results also provide a cautionary note regarding diversity-based selection in time-constrained environments. While \KmeansSel was intended to enhance exploration through geometric clustering, the resulting budget fragmentation led to sub-optimal performance across most metrics. This suggests that in domains where evaluations are computationally expensive, performance-guided approaches may be more valuable than purely geometric diversity. Finally, the success of the incremental approach for the \mariner vessel, where \fullWptSearch failed, suggests that local, focused searches can be more effective at uncovering edge cases in a robust system than global search strategies.

\subsection{Threats to Validity} \label{subsec:threats}
While the empirical evaluation of \approach demonstrates significant improvements in efficiency and undesired behavior detection, several factors may impact the reliability and generalization of our findings. In the following, we outline the potential threats to the validity of our study and the inherent limitations of the proposed approach 

\textit{Internal validity }concerns whether the results are a direct consequence of the approach or uncontrolled variables. A primary treat involves the selection of hyperparameters, such as population size and mutation rates. To mitigate this, we based our search parameters on a prior study (\cite{searchVesselsGECCO2025}) and conducted a preliminary sensitivity analysis of the early stopping mechanism.

\textit{External validity} concerns the generalizability of the empirical evaluation and whether the findings hold across different contexts. While we used one simulator (MSS) and three case studies (\resmus, \nspauv, and \mariner), this selection may limit the broader applicability of the findings. However, we mitigate this by choosing vessels that cover a diverse range of overwater and underwater scenarios with varying environmental complexities. Furthermore, \approach is designed to be domain-independent, enabling adaptation to any waypoint navigation system that supports an incremental software architecture. Nonetheless, the incremental nature of the approach imposes a ``greedy'' limitation, where previous waypoints are fixed once a selection is made for the subsequent search. This may prevent the search from finding a global optimal set of waypoints, which can only be discovered by simultaneously modifying the entire set of waypoints. 

\textit{Construction validity} concerns whether the evaluation metrics accurately reflect the theoretical concepts of testing effectiveness. To provide a comprehensive assessment, we utilized multiple metrics to compare different aspects of the approach's performance. These include hypervolume for objective space coverage, execution time to quantify efficiency, distance to the original waypoint to assess path diversity and proximity, and spatial clustering to evaluate structural diversity. To ensure the reliability of these measurements, we employed statistical tests to analyze the significance and effect size of the observed differences. This multi-metric evaluation, combined with the statistical analysis, ensures that the performance of each \approach is not tied to a single, potentially biased metric. 

\textit{Conclusion validity} addresses the reliability of the statistical relationships drawn from the data. The inherent randomness in both evolutionary algorithms and the maritime simulator can introduce noise. We addressed this by repeating each experimental run 30 times and applying the Mann-Whitney U-test and Vargha-Daleney \Atwelve effect size, following standard empirical guidelines~\cite{ArcuriICSE11}. We acknowledge a limitation regarding budget fragmentation: as noted in the results for \KmeansSel, splitting the evaluation budget across multiple starting points can introduce sensitivity in how the fixed budget is distributed among waypoints, potentially affecting the consistency of the results. Nevertheless, allocating the same budget to each approach yields a comparable analysis and does not favor one approach over another. 

\section{Related Work}\label{sec:related}
The validation of autonomous systems is fundamentally challenging due to model and environment-driven complexities that render conventional software testing methodologies insufficient for guaranteeing behavioral correctness in open and uncertain settings~\cite{birchler2025roadmap}. This uncertainty exacerbates the ``oracle problem''~\cite{afzal2021mithra}, as the absence of exhaustive specifications for every potential interaction makes automated failure identification difficult~\cite{afzal2021mithra}. While previous researchers have proposed diverse validation strategies, including performance-driven metamorphic testing~\cite{ayerdi2022performance}, digital-twin reference models~\cite{somers2023digital}, and reinforcement-learning-guided test generation~\cite{humeniuk2024reinforcement}, these methods often require substantial engineering effort to maintain model fidelity. More critically, these existing frameworks struggle to systematically navigate the near-infinite operational space inherent in autonomous navigation~\cite{birchler2025roadmap}. Consequently, there is a need for automated testing strategies capable of exploring high-dimensional input spaces to identify failure-indicating scenarios that manual design cannot achieve. 


To address the navigational validation of maritime systems, researchers have proposed diverse simulation and formal frameworks. \citet{dai2024testing} reduce the logistical risks of real-world vessel trials by injecting historical environmental and navigational data into a virtual-reality simulator to improve scenario fidelity and reproducibility, while \citet{VVANavigation} directly target the verification and validation of AI-driven navigation logic in simulation. Notably, \citet{chua2022development} propose a three-stage testing framework that establishes waypoint-tracking as the foundational behavioral unit for AV testing. At the system level, scenario-based testing structures the operational space into COLREGs-governed encounters designed to stress vessel navigation behavior~\cite{hake2025safety, pedersen2023generating}. Determining the correctness of vessel behavior within these scenarios requires machine-checkable compliance criteria; to this end, \citet{gleeson2024colreg} propose a temporal-context-aware classification and a mathematical compliance evaluation function, while \citet{hagen2023safety} formulate steering and sailing rules as mathematical expressions to enable automatic evaluation. However, these scenario-based frameworks focus primarily on evaluating pre-defined collision avoidance encounters rather than exploring the combinatorial space of arbitrary waypoint coordinate sequences, leaving edge-case navigation failures triggered by specific geometric path configurations largely undetected. Our approach \approach addresses this gap by systematically exploring the coordinate space by decomposing the global trajectory into sequential waypoint subproblems, allowing the search to directly expose localized geometric vulnerabilities without requiring exhaustive full-path simulations.

Despite these advances, the combinatorial space of navigation scenarios and waypoint configurations remains too vast for manual or exhaustive exploration. While Gaussian Process-guided sampling~\cite{SMTwGaussian} and adaptive sampling directed by Signal Temporal Logic robustness metrics~\cite{pedersen2025formalizing, kemna2025smart} have improved failure discovery, a critical limitation persists; none of these works systematically partitions the waypoint navigation test space into tractable subproblems or exploits the sequential structure of paths to enable early failure detection. In particular, all existing methods require full-path simulations to evaluate a single candidate waypoint set, so failures at early waypoints are only discovered after the entire trajectory has been simulated, incurring substantial detection latency and computational cost. This inefficiency motivates the search-based decomposition approach adopted in \approach, which focuses on the sequential dependencies inherent in autonomous navigation.

Our work is situated within the domain of Search-Based Software Engineering (SBSE), which frames software engineering tasks as optimization problems and applies metaheuristic algorithms to navigate large, complex solution spaces~\cite{harman2001search}. Multi-objective evolutionary algorithms, particularly Non-Dominated Sorting Genetic Algorithm II (NSGA-II), have emerged as the dominant paradigm for problems characterized by competing objectives. In the maritime domain, NSGA-II has been applied to route optimization problems involving trade-offs between voyage time, fuel consumption, and navigational risk~\cite{ma2021green}, as well as to COLREGs-compliant collision avoidance decision-making for autonomous surface ships~\cite{liang2024improved}. While these applications focus on optimizing the systems themselves, the principles of SBSE can be extended to the validation process through Search-Based Testing (SBT). SBT has proven effective for autonomous systems by using reinforcement learning to seed initial populations~\cite{humeniuk2024reinforcement} or multi-objective genetic algorithms to prioritize test cases in virtual environments~\cite{humeniuk2022search, birchler2023single}. In the maritime context, \citet{searchVesselsGECCO2025} presented WPgen, an NSGA-II approach that generates waypoint perturbations to identify navigation settings triggering self-adaptation. However, WPgen and similar whole-path SBT tools do not exploit the sequential nature of waypoint navigation, often requiring the simulation of entire trajectories to evaluate a single candidate set, thereby incurring significant detection latency.

A persistent challenge in SBT is the inability of Pareto-based optimization to guarantee coverage of all failure-revealing regions in high-dimensional spaces~\cite{sorokin2025can}. This has motivated decomposition-based evolutionary algorithms that break complex global objectives into simpler, sequential subproblems~\cite{panichella2018incremental, panichella2014improving}. Critically, research confirms that such decomposition-based strategies scale significantly better than monolithic NSGA-II approaches when applied to complex programs~\cite{zheng2016comparison}. Taken together, these works establish that decomposing a high-dimensional search space into sequential sub-searches improves both coverage and efficiency, a principle \approach applies specifically to the waypoint navigation test space, where each waypoint is addressed by a targeted evolutionary search to minimize detection latency and maximize early failure discovery.

\section{Conclusions and Future Work}\label{sec:conclusion}
Testing autonomous vessels in simulation is challenging because it must account for a wide range of environmental conditions and possible navigation routes, significantly increasing simulation time. Standard search-based testing methods often evolve an entire set of waypoints simultaneously, leading to high detection latency and high-dimensional search spaces that may overlook failures occurring early in a trajectory. To address these efficiency hurdles, we proposed \approach, a multi-objective evolutionary strategy that decomposes the global search into incremental waypoint evaluations. By fixing previous waypoints and evolving only the current waypoint, the approach mimics the operational logic of navigation software and ensures that failures at earlier waypoints are explored first. The replication package containing the source code, datasets, experimental results, and instructions required to reproduce the results presented in this paper is publicly available on Zenodo~\cite{replicationIncWP}.

Our empirical evaluation compared five selection methods (\KneeSel, \MaxInstabilitySel, \MinDiffWP, \RandomSel, and \KmeansSel) against two baselines (\RandomSel and \fullWptSearch) across three case studies containing one overwater vessel (\mariner) and two underwater vessels (\resmus and \nspauv). The results demonstrate that \approach is a more efficient alternative to a full set of waypoint approach (\fullWptSearch). While global search methods like \fullWptSearch can offer superior hypervolume for the entire set of waypoints due to higher global exploration, it suffers from excessive computational time. In contrast, \approach significantly reduces detection latency, detecting undesired navigation behaviors faster. The choice of selection strategy proved to be a primary factor in determining both search performance and population diversity. Overall, objective-guided variations, particularly \MaxInstabilitySel and \KneeSel, were found to be the most crucial for rapid failure discovery.

For future work, the domain-independent architecture of \approach allows these same methodologies to be utilized across different waypoint navigation systems. Furthermore, by leveraging a dataset of waypoints known to cause undesired behavior, a preliminary prediction system could be developed to anticipate navigation failures without relying on the full simulator. This extension would significantly reduce the total computational resources required for validation.

\section*{Acknowledgments}

K. Nylænder and S. Ali are supported by the Co-tester project 
(Project \#314544), funded by the Research Council of Norway. 
K. Nylænder, S. Ali, and Paolo Arcaini are also supported by 
the RoboSAPIENS project, funded by the European Commission’s 
Horizon Europe programme (Grant Agreement \#101133807). 
P. Arcaini was also partly supported by the ASPIRE grant 
No. JPMJAP2301, JST. Aitor Arrieta is part of the Systems 
and Software Engineering group of Mondragon Unibertsitatea 
(IT1519-22), supported by the Department of Education, 
Universities and Research of the Basque Country.

\bibliographystyle{ACM-Reference-Format}  
\bibliography{references} 
\end{document}